\documentclass[letterpaper,twocolumn,10pt]{article}
\usepackage{usenix}

\usepackage{amsmath}
\usepackage{amsthm}
\usepackage{amssymb}
\usepackage{mathtools}
\usepackage{bm}
\usepackage[notext]{stix2}
\theoremstyle{plain}

\newtheorem{proposition}{Proposition}[section]

\theoremstyle{definition}
\newtheorem{definition}{Definition}[section]

\theoremstyle{remark}

\usepackage{graphicx}
\usepackage{tikz}
\usepackage{fontawesome5}
\usetikzlibrary{arrows.meta,positioning}
\usepackage{pgfplots}
\usepackage{pgfplotstable}
\usepackage{subcaption}
\usepackage{rotating}

\pgfplotsset{compat=1.17}

\usetikzlibrary{
  shapes.geometric,
  arrows,
  external,
  pgfplots.groupplots,
  matrix,
  patterns
}

\usepackage{array}
\usepackage{booktabs}
\usepackage{multirow}
\usepackage{makecell}
\usepackage{colortbl}
\usepackage{collcell}
\usepackage{csvsimple}

\newcolumntype{L}[1]{>{\raggedright\arraybackslash}m{#1}}
\newcolumntype{C}[1]{>{\centering\arraybackslash}m{#1}}

\usepackage[ruled,vlined,linesnumbered]{algorithm2e}

\usepackage{enumitem}
\usepackage{nicefrac}
\usepackage{siunitx}
\usepackage{framed}
\usepackage{soul}
\usepackage{stackrel}
\usepackage{xparse}
\usepackage{xspace}
\usepackage{fp}
\usepackage{tcolorbox}
\usepackage{centernot}
\usepackage{pifont}
\usepackage{xurl}
\usepackage{xcolor}

\usetikzlibrary{plotmarks}

\newtcolorbox{examplebox}[1][]{
  colback=white,
  colframe=black,
  title=Example,
  fonttitle=\bfseries,
  #1
}

\definecolor{NavyBlue}{RGB}{31,73,125}
\definecolor{SteelBlue}{RGB}{70,130,180}
\definecolor{AcadBlack}{RGB}{0,0,0}
\definecolor{AcadNavy}{RGB}{27,42,65}
\definecolor{AcadSteel}{RGB}{58,95,125}
\definecolor{AcadSlate}{RGB}{74,93,115}
\definecolor{AcadBurgundy}{RGB}{122,31,43}
\definecolor{AcadTeal}{RGB}{31,95,91}
\definecolor{AcadOlive}{RGB}{90,111,44}
\definecolor{AcadCharcoal}{RGB}{74,74,74}
\definecolor{steelblue76114176}{RGB}{76,114,176}
\definecolor{peru22113282}{RGB}{221,132,82}
\definecolor{mediumseagreen85168104}{RGB}{85,168,104}
\definecolor{indianred1967882}{RGB}{196,78,82}

\DeclareGraphicsExtensions{
  .pdf,
  .png,
  .jpg,
  .jpeg
}

\newcommand{\myparagraph}[1]{\smallskip\noindent\textbf{#1}:\xspace}

\newcounter{note}[section]

\renewcommand{\thenote}{\thesection.\arabic{note}}

\newcommand{\zh}[1]{\refstepcounter{note}{\bf \textcolor{red}{$\ll$ZH~\thenote: {\sf #1}$\gg$}}}

\newcommand{\chkmrk}{\ding{52}\xspace}
\newcommand{\xmark}{\ding{55}\xspace}

\newcommand{\secref}[1]{\mbox{Sec.~\ref{#1}}\xspace}

\newcommand{\figref}[1]{\mbox{Fig.~\ref{#1}}\xspace}

\newcommand{\tblref}[1]{\mbox{Table~\ref{#1}}\xspace}

\newcommand{\appref}[1]{\mbox{App.~\ref{#1}}\xspace}
\newcommand{\eqnref}[1]{\mbox{Eq.~(\ref{#1})}\xspace}

\newcommand{\dfnref}[1]{\mbox{Definition~\ref{#1}}\xspace}

\newcommand{\notationProcedure}[1]{\mathop{\mathsf{#1}}\nolimits}
\newcommand{\notationLabel}[1]{\mathrm{#1}}

\newcommand{\ProbabilitySymbol}{\mathbb{P}}
\newcommand{\ExpectationSymbol}{\mathbb{E}}

\newcommand{\IndicatorSymbol}{\mathbf{1}}

\newcommand{\Norm}[2]{\ensuremath{\left\Vert{#2}\right\Vert_{#1}}\xspace}

\newcommand{\euclideanNorm}[1]{\ensuremath{\Norm{2}{#1}}\xspace}

\NewDocumentCommand{\genericNat}{ g }{\ensuremath{z\IfNoValueF{#1}{_{#1}}}\xspace}

\newcommand{\probb}[2]{\ensuremath{\ProbabilitySymbol_{#2}\left({#1}\right)}\xspace}

\NewDocumentCommand{\expv}{ o g }{\ensuremath{\ExpectationSymbol\IfNoValueF{#1}{_{#1}}\left({#2}\right)}\xspace}
\NewDocumentCommand{\gradient}{ g }{\ensuremath{\nabla\IfNoValueF{#1}{_{#1}}}\xspace}
\newcommand{\cset}[3]{\ensuremath{#1\{}{#2}\ensuremath{\;#1|} \ifmmode{\;}\fi {#3}\ensuremath{#1\}}\xspace}
\newcommand{\cprob}[3]{\ensuremath{\ProbabilitySymbol#1(}{#2}\ensuremath{\;#1|} \ifmmode{\;}\fi {#3}\ensuremath{#1)}\xspace}
\newcommand{\cprobb}[4]{\ensuremath{\ProbabilitySymbol_{#4}#1(}{#2}\ensuremath{\;#1|} \ifmmode{\;}\fi {#3}\ensuremath{#1)}\xspace}
\newcommand{\cexpv}[3]{\ensuremath{\ExpectationSymbol#1(}{#2}\ensuremath{\;#1|} \ifmmode{\;}\fi {#3}\ensuremath{#1)}\xspace}

\NewDocumentCommand{\IndicatorFunction}{ g }{%
  \ensuremath{\IndicatorSymbol\IfNoValueF{#1}{\!\left\{#1\right\}}}\xspace}

\newcommand{\NullHypothesis}{\ensuremath{\mathcal{H}_0}\xspace}
\newcommand{\AlternateHypothesis}{\ensuremath{\mathcal{H}_1}\xspace}
\newcommand{\NullSurrogateHypothesis}{\ensuremath{\mathcal{H}_0'}\xspace}

\newcommand{\AlignmentParameter}{\ensuremath{\beta}\xspace}
\newcommand{\AlignmentBound}{\ensuremath{\gamma}\xspace}
\newcommand{\StatisticalBound}{\ensuremath{\alpha}\xspace}
\newcommand{\FDRBound}{\ensuremath{\epsilon}\xspace}

\newcommand{\SurrogateAuditStatisticsDist}{\ensuremath{P_{0}'}\xspace}
\newcommand{\SurrogateAuditStatisticsDistSet}{\ensuremath{\mathcal{P}_{0}'}\xspace}

\newcommand{\AuditStatisticsDist}{\ensuremath{P_{0}}\xspace}
\newcommand{\AuditStatisticsDistSet}{\ensuremath{\mathcal{P}_{0}}\xspace}

\newcommand{\AdmissibleInputs}{\ensuremath{\Lambda}\xspace}

\NewDocumentCommand{\AuditedDataset}{ g }{\ensuremath{X\IfNoValueF{#1}{_{#1}}}\xspace}
\NewDocumentCommand{\MarkedAuditedDataset}{ g }{\ensuremath{X^{\ast}\IfNoValueF{#1}{_{#1}}}\xspace}
\NewDocumentCommand{\SelectedSecret}{ g }{\ensuremath{K\IfNoValueF{#1}{_{#1}}}\xspace}
\NewDocumentCommand{\Randomness}{ g }{\ensuremath{R\IfNoValueF{#1}{_{#1}}}\xspace}
\NewDocumentCommand{\SecretSet}{ g }{\ensuremath{S\IfNoValueF{#1}{_{#1}}}\xspace}
\newcommand{\MLModel}{\ensuremath{f}\xspace}
\newcommand{\DetectionResult}{\ensuremath{b}\xspace}
\newcommand{\DataMarking}{\ensuremath{\notationProcedure{Mark}}\xspace}
\newcommand{\UseDetection}{\ensuremath{\notationProcedure{Detect}}\xspace}
\newcommand{\MaliciousClaimant}{\ensuremath{\mathsf{adv}}\xspace}

\NewDocumentCommand{\ReferenceDataset}{ g }{\ensuremath{Z\IfNoValueF{#1}{_{#1}}}\xspace}

\newcommand{\Data}{\ensuremath{x}\xspace}

\newcommand{\AuditStatistics}{\ensuremath{\Delta}\xspace}

\newcommand{\RejectionRegion}{\ensuremath{\mathcal{R}}\xspace}

\newcommand{\VisualEncoder}{
\ensuremath{\phi_{\mathrm{img}}}\xspace
}

\newcommand{\TextEncoder}{
\ensuremath{\phi_{\mathrm{text}}}\xspace
}
\newcommand{\SelectedClass}{
\ensuremath{c}\xspace
}
\newcommand{\LabelingScore}[1]{
\ensuremath{r_{#1}}\xspace
}

\newcommand{\dilutionRatio}{\ensuremath{\rho}\xspace}

\newcommand{\AttackSuccessRate}{\ensuremath{\notationLabel{ASR}}\xspace}

\begin{document}

\date{}
\title{
  \Large\bf Hypothesis Misalignment in ML Data-Use Auditing:\\
  When Statistical Guarantees Fail to Control False Accusations
}

\author{
  {\rm Zonghao Huang}\\
  Duke University
  \and
  {\rm Shaheer Abbasi}\\
  University of Houston
  \and
  {\rm Michael K. Reiter}\\
  Duke University
}

\maketitle

\begin{abstract}
Detection results from data-use auditing methods can be used to 
support claims that a machine learning (ML) model was trained on particular 
data in copyright, licensing, and regulatory settings.
Many existing methods 
formulate data-use detection as a statistical hypothesis test and report 
quantities such as $p$-values or $e$-values. These quantities provide 
statistical guarantees: for example, they can be thresholded to control 
the probability of incorrectly rejecting the tested null hypothesis. However, 
we show that such guarantees do not necessarily control the probability of 
falsely accusing an innocent model owner of having used a particular 
dataset in training. As a result, statistically significant detection 
results may create a false sense of evidentiary reliability.
The root cause is a mismatch between the hypothesis tested by an auditing 
method and the underlying data-use hypothesis of interest. In particular, 
many methods test a surrogate hypothesis, such as the absence of certain 
model behavioral signals, rather than whether the audited data were actually 
used during training. We formalize this mismatch as \emph{hypothesis misalignment} 
and derive an exact characterization of how hypothesis alignment governs the
transfer of a statistical guarantee to a false-detection guarantee.
We further show 
that hypothesis misalignment enables \emph{false-claim attacks}, in which a 
statistically valid rejection of a surrogate null hypothesis is converted into 
a false inference of data use. Finally, we empirically demonstrate false-claim 
attacks against representative data-use auditing methods that lack hypothesis 
alignment.
\end{abstract}

\begin{figure}[!t]
  \centering
  \includegraphics[width=\columnwidth]{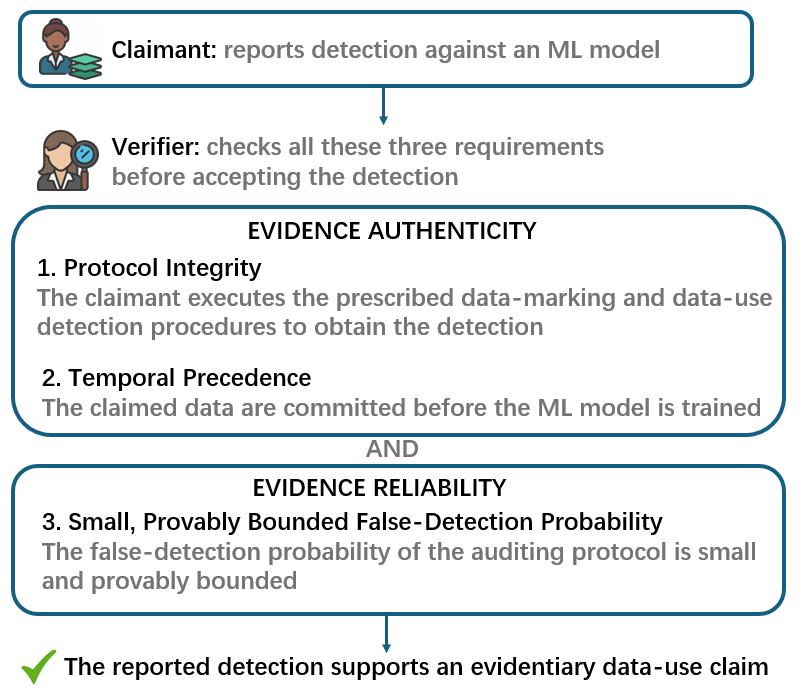}
  \caption{Three jointly necessary requirements that a verifier must 
    confirm before accepting a data-use auditing method's detection result 
    as evidence supporting a data-use claim.}
  \label{fig:evidentiary-requirements}
\end{figure}

\section{Introduction}
\label{sec:introduction}

Recent advances in machine learning (ML) have been driven by access to
large-scale training datasets. Yet model developers often provide limited
information about the origins of their training data, giving rise to legal
and policy disputes over potentially unauthorized data 
use~\cite{Hill2020,times2023:copyright}. This lack of transparency has 
resulted in growing demand for mechanisms that enable data owners
to determine whether their data were used during model training and thereby
ensure accountability in ML development. In response, a growing body of work has
proposed \emph{data-use auditing} methods that allow data owners to mark or register
data before publication and later test whether a deployed model used those
data during training~\cite{
sablayrolles2020:radioactive,
maini2021:dataset,
li2022:untargeted,
guo2023:domain,
wei2024:proving,
huang2024:auditdata,
wenger2024:data,
guo2024:zeromark,
huang2025:auditinstance,
chen2025:anonymity,
lou2026:dataguard}.
Unlike membership inference attacks~\cite{
    shokri2017:membership,
    liu2021:encodermi,
    carlini2022:membership,
    ye2022:enhanced}, which typically infer whether an individual data point was
used in training, data-use auditing methods proactively introduce detectable 
signals into data or aggregate evidence across multiple data points, and often
formulate data-use detection as a statistical hypothesis test that yields
quantities such as $p$-values or $e$-values~\cite{vovk2021:values} with associated
statistical guarantees.

Because data-use auditing methods are designed to provide reliable detection
and formal statistical guarantees, their detection results may be presented as evidence
supporting claims of copyright infringement, license violations, or regulatory
noncompliance. In such high-stakes settings, a trusted third party, 
the \emph{verifier}, must determine whether the results reliably support
the underlying data-use claim.
We identify and formalize three necessary
requirements that a verifier should confirm before accepting an
\emph{evidentiary data-use claim}. First, \emph{protocol integrity} requires
the claimant (i.e., the data owner) to faithfully execute the prescribed
data-use auditing protocol. Second, \emph{temporal precedence} requires the
audited data to have been committed to and published before the eventual audited model
was trained or deployed. Third, the auditing method must provide a
\emph{small, provably bounded false-detection probability}: a small and provable upper
bound on the probability of reporting a detection result against an innocent
model.

Many existing auditing methods do not provide a small, provably 
bounded false-detection probability. Instead, they report statistical quantities
to characterize the significance of a detection result~\cite{li2022:untargeted,
guo2024:zeromark,du2025:sok} and, 
in some cases (e.g.,~\cite{trzaskowski2025:badi}), interpret these quantities 
as if they directly bounded the false-detection probability.
The reason why these statistical guarantees do not necessarily translate to false-detection 
bounds is that auditing methods rarely test the data-use hypothesis directly.
Instead, they test a surrogate hypothesis, for example, whether the audited
dataset receives unusually high membership-inference 
scores~\cite{maini2021:dataset,chen2025:anonymity,zhao2025:unlocking} or whether the
model responds strongly to an embedded signal~\cite{li2022:untargeted,guo2023:domain,guo2024:zeromark}. 
The statistical guarantee from a valid hypothesis test therefore 
controls the probability of falsely rejecting the surrogate null hypothesis, 
but does not necessarily bound the probability of falsely claiming that 
the model used the audited data.

We formalize this gap through \emph{hypothesis misalignment}, which captures
how much the surrogate hypothesis test can reject outcomes that nevertheless
arise under the data-use null. We quantify this effect through a
hypothesis-alignment lower bound $\AlignmentBound$, where
$1-\AlignmentBound$ represents the corresponding misalignment.
We prove that if an auditing protocol has statistical bound $\StatisticalBound$ 
and a provable hypothesis-alignment lower bound $\AlignmentBound$, then its worst-case
false-detection probability is at most
\begin{equation}
\min\left\{
1,
\StatisticalBound+1-\AlignmentBound
\right\}.
\end{equation}
Perfect hypothesis alignment, corresponding to $\AlignmentBound = 1$,
therefore transfers the statistical guarantee
directly to a false-detection guarantee,
whereas the absence of any positive provable alignment bound yields only the
trivial false-detection bound of one.

Using this framework, we analyze existing auditing methods in three broad
categories. \emph{Score-comparison-test-based methods} compare model-derived
scores between the audited and reference datasets, whereas
\emph{external-signal-test-based methods} test whether a model responds to a
claimant-chosen signal embedded in the audited data. These two classes generally
lack a positive provable hypothesis-alignment bound and therefore their
statistical guarantees alone do not yield
a small, provably bounded false-detection probability. In contrast,
\emph{randomness-violation-test-based methods} test for deviations from the
distribution induced by secret marking randomness. Under faithful protocol
execution, these methods achieve perfect hypothesis alignment, allowing their
statistical guarantees to transfer directly to false-detection guarantees with
the same bound.

The lack of a nontrivial false-detection guarantee creates an opportunity for
\emph{false-claim attacks}. A malicious claimant strategically selects
protocol-permitted inputs, such as the audited dataset or an embedded signal,
to increase the probability that an innocent model produces a detection
result. Crucially, the claimant still follows the prescribed auditing protocol
and commits to the audited data before the eventual audited model is trained or 
deployed, thereby preserving both protocol integrity and temporal precedence. The
vulnerability arises not from improper protocol execution, but from the
auditing method's failure to provide a false-detection guarantee uniformly over
the claimant-controlled inputs that its protocol permits.

We instantiate false-claim attacks against representative data-use auditing
methods for image classifiers and large language models (LLMs). For
score-comparison-test-based and external-signal-test-based methods, strategically selected
protocol-permitted inputs frequently produce detection results against models
that did not use the claimed data. In several settings, the attack success
rate reached $100\%$ and remained far above the advertised statistical bound.
Critically, these false detections can nevertheless be accompanied by
apparently strong statistical significance (e.g., an extremely low $p$-value), 
creating the misleading impression that the underlying data-use detection is 
supported by significant statistical evidence.
These results demonstrate that a statistical guarantee alone does not control
false accusations when the tested surrogate hypothesis is misaligned with the
underlying data-use hypothesis. Consequently, statistically significant
detection results from such methods should not be treated as reliable evidence
of data use unless a sufficiently strong hypothesis-alignment bound or an
independent false-detection guarantee is established.

In summary, this work makes the following contributions:

\begin{itemize}[leftmargin=1em,labelwidth=*,align=left]
    \item We formalize the requirements for evidentiary data-use claims and
    introduce \emph{hypothesis alignment} to characterize when an auditing
    method's statistical guarantee yields a false-detection guarantee. We
    derive a worst-case false-detection bound as a function of the statistical
    bound and a provable alignment lower bound.

    \item We introduce \emph{false-claim attacks}, in which a malicious
    claimant strategically selects protocol-permitted inputs while preserving
    protocol integrity and temporal precedence, with the goal of causing a
    data-use auditing method to produce statistically significant detection
    results against innocent models.

    \item We analyze data-use auditing methods across three classes and
    evaluate false-claim attacks on representative methods for image classifiers
    and LLMs. The attacks achieve substantial success against score-comparison-test-based
    and external-signal-test-based methods, whereas randomness-violation-test-based 
    methods achieve perfect hypothesis alignment under faithful protocol execution 
    and so exhibit empirical false-detection rates consistent with their provable bounds.
\end{itemize}

\section{Related Work}  \label{sec:related_work}

\subsection{ML Data-Use Auditing}  
\label{sec:related_work:data_use_auditing}

Previous works have proposed data-use auditing methods for a variety of ML domains,
including image classification~\cite{
sablayrolles2020:radioactive,
li2022:untargeted,
guo2023:domain,
guo2024:zeromark,
wenger2024:data,
chen2025:anonymity},
natural language processing~\cite{wei2024:proving,zhao2025:unlocking,qi2026:auditing},
text-to-image generation~\cite{wang2024:diagnosis,li2025:towards,cui2025:ft},
and more general model and data modalities~\cite{huang2024:auditdata}.
Other work considers additional model classes and application
settings~\cite{guo2025:audio,yuan2026:victor,liu2026:auditing}.
Many of these methods formulate data-use detection as a statistical
hypothesis test over an observable property of the audited model, such as
model-derived score differences~\cite{
carlini2022:membership,
ye2022:enhanced,
maini2021:dataset,
chen2025:anonymity},
responses to embedded signals~\cite{
li2022:untargeted,
guo2023:domain,
guo2024:zeromark,
wenger2024:data},
or deviations from distributions induced by secret marking
randomness~\cite{
sablayrolles2020:radioactive,
huang2024:auditdata,
zhang2025:position,
huang2025:auditinstance}.

In this work, we examine whether the statistical guarantees provided 
by existing data-use auditing methods are sufficient to support 
evidentiary data-use claims. We formalize this question through 
hypothesis (mis)alignment and study the resulting vulnerability 
to false-claim attacks.

\subsection{Membership-Inference Attacks for Training-Data Proofs}
\label{sec:related_work:mia}

Zhang et al.~\cite{zhang2025:position} study whether membership-inference
attacks (e.g.,~\cite{carlini2022:membership,ye2022:enhanced}) 
can serve as training-data proofs and argue that they generally cannot
provide evidentiary claims because their false-detection rates cannot be
reliably bounded. As possible alternatives, they identify
several approaches, including randomly sampled canaries~\cite{carlini2019:secret}, 
watermarked training data, and data extraction attacks~\cite{carlini2021:extracting}.

Our work studies a different class of methods, namely \emph{data-use auditing}
methods. Unlike membership-inference attacks, data-use auditing methods are 
intended to support data-use claims and often accompany their detections 
with formal statistical guarantees, such as those derived from $p$-values 
or $e$-values.

We also evaluate the watermarking-based direction proposed by
Zhang et al.~\cite{zhang2025:position}. Many existing data-use auditing methods 
(e.g.,~\cite{sablayrolles2020:radioactive,li2022:untargeted,wenger2024:data})
follow this proactive paradigm: they embed signals or watermarks into training data 
before release, and later formulate the data-use detection as a statistical
hypothesis test. However, we show that even when these methods
provide a valid statistical guarantee, that guarantee need not yield a small, 
provably bounded false-detection probability. When the tested surrogate hypothesis 
is misaligned with the underlying data-use hypothesis, a statistically valid
rejection of the surrogate null can still lead to a false inference of data use.
We further demonstrate this failure mode empirically through false-claim attacks 
against representative data-use auditing methods.

\subsection{Attacks on ML Data-Use Auditing}
\label{sec:related_work:attack}
\label{sec:related_work:false_claim}

Prior work studies attacks in which a model trainer attempts to evade
data-use auditing by modifying training data, the learning procedure, or the
deployed model's responses~\cite{
huang2023:mendata,
huang2024:auditdata,
shao2025:databench,
chen2025:anonymity,
zhu2025:evading,
ren2026:dwbench}.
These attacks seek to suppress detection of actual unauthorized data use. In
contrast, we study false accusations, where a malicious claimant seeks a
detection result against a model that did not use the claimed data.

To our knowledge, this work presents the first false-claim attacks against
data-use auditing that preserve protocol integrity and temporal precedence.
In our attacks, the malicious claimant commits to protocol-permitted inputs
before the eventual audited model is trained and faithfully executes the
prescribed auditing procedure. In contrast, recent forge
attacks~\cite{shao2025:databench} construct the claimed data after querying the
trained target model, violating both requirements; a verifier can therefore
reject the resulting detections based on these violations. Because our attacks
satisfy both requirements, our false detections cannot be dismissed on these
grounds. Instead, our results expose a distinct reliability failure: without a
sufficiently strong, provable hypothesis-alignment bound, even a statistically
valid rejection of the tested surrogate null does not imply a small, provably
bounded false-detection probability.

False claims have also been studied in model-ownership
resolution~\cite{liu2024:false}, where a malicious model owner falsely accuses
another party of copying or stealing its model. That setting concerns whether
one model was derived or copied from another, whereas data-use auditing concerns whether
particular data were used during training. We therefore study a distinct claim,
threat model, and class of techniques.

\section{Evidentiary Data-Use Claim}  \label{sec:background}

\subsection{Threat Model} \label{sec:background:threat_model}

We consider a setting of evidentiary data-use claims involving three entities:
a claimant, a model owner, and a verifier.

The claimant owns a dataset and publishes either the dataset itself or an
altered version of it online. To later establish evidence of unauthorized use
of the data in an ML model, the claimant may apply a data-use auditing method
before publication. If required by the auditing method, this involves applying
a data-marking algorithm to embed marks into the data.

The model owner trains and deploys an ML model that may or may not have used
the claimant's published data during training. After deployment, the claimant
runs the data-use detection procedure prescribed by the auditing method on the
deployed model. If the detection procedure returns a detection result, the
claimant may present this result as evidence that the model was trained using
the claimant's data.

The verifier is a trusted, independent party that evaluates whether the
evidence presented by the claimant sufficiently supports the data-use claim.
Rather than determining the model's true training data directly, the verifier
assesses whether the claimant has provided reliable evidence that the deployed
model used the audited dataset in its training. The objective of this paper 
is to formalize the conditions under which a data-use auditing method's 
detection result can be regarded as reliable evidence in an 
evidentiary data-use claim.

\subsection{Data-Use Auditing}  \label{sec:background:data_use_auditing}

Data-use auditing aims to determine whether a published dataset was used to
train a given ML model. A typical data-use auditing method consists of two
procedures: a data-marking algorithm $\DataMarking$, executed before data
publication, and a data-use detection algorithm $\UseDetection$, executed
after the eventual audited model is deployed.

\myparagraph{Data marking}
The data-marking algorithm takes as input a raw dataset $\AuditedDataset$ and,
when permitted by the auditing method, an optional claimant-selected input
$\SelectedSecret$. This input represents a signal chosen by the claimant
before publication, such as a backdoor trigger pattern in backdoor-based
auditing methods~\cite{li2022:untargeted,tang2023:did}. The algorithm may 
additionally use marking randomness $\Randomness{\DataMarking}$, which is 
sampled according to the marking protocol
rather than selected by the claimant (see below). We write 
\begin{equation}
(\MarkedAuditedDataset,\SecretSet)
\gets
\DataMarking(\AuditedDataset;\SelectedSecret,\Randomness{\DataMarking}),
\label{eqn:marking}
\end{equation}
where $\MarkedAuditedDataset$ is the dataset subsequently published and
$\SecretSet$ contains the private information retained for use by the
detection procedure. For randomized marking methods, such as the
data-marking algorithms of Radioactive Data~\cite{sablayrolles2020:radioactive} 
and the auditing framework of Huang et al.~\cite{huang2024:auditdata}, 
$\Randomness{\DataMarking}$ may be generated from
a random seed. Once $\SelectedSecret$ and $\Randomness{\DataMarking}$ are fixed,
$\DataMarking$ is deterministic. If a method does not permit a
claimant-selected signal, then $\SelectedSecret$ is empty; if its marking
procedure is deterministic, then $\Randomness{\DataMarking}$ is empty.
For methods that do not modify the published
data~\cite{maini2021:dataset,zhao2025:unlocking}, this formulation includes
the special case $\MarkedAuditedDataset=\AuditedDataset$. In this case,
$\SecretSet$ contains any private auxiliary information used by the detection
procedure, such as a private non-member dataset~\cite{maini2021:dataset}.

\myparagraph{Data-use detection}
After an ML model $\MLModel$ is deployed, the data-use detection algorithm 
$\UseDetection$ takes as input $\MLModel$, the published audited dataset 
$\MarkedAuditedDataset$, and the secret information $\SecretSet$. The algorithm 
may additionally use detection randomness $\Randomness{\UseDetection}$, which 
is sampled according to the detection protocol rather than selected by the claimant. 
It outputs a binary result $\DetectionResult\in\{0,1\}$:
\begin{equation}
    \DetectionResult
    \gets
    \UseDetection(\MLModel, \MarkedAuditedDataset, \SecretSet; \Randomness{\UseDetection}).
\label{eqn:audit}
\end{equation}
Here, $\DetectionResult=1$ indicates that the auditing method detects use of $\MarkedAuditedDataset$ 
in training $\MLModel$, whereas $\DetectionResult=0$ indicates non-detection. Once all 
inputs and $\Randomness{\UseDetection}$ are fixed, $\UseDetection$ is deterministic. 
If the detection procedure is deterministic, then $\Randomness{\UseDetection}$ is empty.

\subsection{Requirements for Evidentiary Data-Use Claim} \label{sec:background:requirements}

In the data-use-auditing setting, a detection result 
may be presented as evidence that the model owner used the claimant's data 
during training. This naturally raises the following question: Under what 
conditions should a verifier accept a detection result as evidence of 
data use?

We formalize three necessary requirements for using a detection result as 
evidentiary support for a data-use claim, defined as follows:

\begin{definition}[Evidentiary Data-Use Claim]
A detection result can be used as evidentiary support for a data-use claim 
only if the following requirements are satisfied:
\begin{enumerate}[nosep,leftmargin=1em,labelwidth=*,align=left]
\item Protocol integrity;
\item Temporal precedence;
\item Small, provably bounded false-detection probability.
\end{enumerate}
\end{definition}

These three requirements must be confirmed by the verifier before
accepting the detection result as evidence on data-use claim.

\myparagraph{Protocol integrity}
Protocol integrity requires the claimant to execute the prescribed data-use
auditing protocol faithfully, including both the data-marking procedure
$\DataMarking$ and the data-use detection procedure $\UseDetection$. The
claimant may choose any protocol inputs that the auditing method permits the
claimant to select, including the raw dataset $\AuditedDataset$ and the
optional claimant-selected input $\SelectedSecret$. However, once these inputs
are fixed at the stage prescribed by the protocol, the claimant must execute
the prescribed algorithms as specified. In particular, any marking or
detection randomness must be sampled according to the protocol rather than
strategically selected, and the claimant must not search over multiple
executions, alter intermediate values or outputs, or selectively report
favorable results unless such behavior is explicitly permitted and accounted
for by the protocol.

Before accepting a detection result as evidence of data use, the verifier must
be able to verify that both procedures were executed as specified using the
claimant-selected inputs $\AuditedDataset$ and, when applicable,
$\SelectedSecret$, together with randomness generated according to the
protocol. For example, the claimant may commit to $\AuditedDataset$ and
$\SelectedSecret$ at the stages prescribed by the protocol, while the marking
and detection randomness is generated through a mechanism that prevents
strategic selection by the claimant. The claimant can later reveal the
committed values and relevant randomness to the verifier, who can rerun
$\DataMarking$ and $\UseDetection$ to confirm that they reproduce
$\MarkedAuditedDataset$, $\SecretSet$, and the reported detection result.
Private values need only be revealed to the verifier rather than made public.
Standard cryptographic mechanisms, including commitment schemes, can support
such verification
(e.g.,~\cite{damgard1999:commitment,goldreich2004:foundations}).

Some data-use auditing methods
(e.g.,~\cite{maini2024:llm,lou2026:dataguard}) assume that the audited and
reference datasets are sampled i.i.d.\ from the same underlying distribution.
Such an assumption poses a particular challenge for an evidentiary claim:
although a verifier can observe the audited and reference datasets, the verifier generally
cannot verify from these datasets alone that they were in fact generated
independently from the same distribution. At most, the verifier can test
observable properties of the datasets for consistency with this assumption,
which does not establish that the assumed sampling process actually occurred.
For example, the verifier can apply statistical tests to check whether the
distributions of the two datasets are indistinguishable.
While we permit the verifier to perform such statistical tests, 
we thus do not include the unverifiable i.i.d.\ data-generation assumptions 
within the requirements of protocol integrity.
Protocol integrity concerns requirements that can be verified by the
verifier, such as whether the prescribed algorithms were executed on
committed inputs using randomness sampled according to the protocol.

\myparagraph{Temporal precedence}
Temporal precedence requires that the audited data should be published before the 
eventual audited model is trained and deployed. Otherwise, the eventual audited model cannot have 
used the audited data during training because the audited data did not exist 
at the time when the model was trained. Consequently, attacks that generate forged 
audited datasets using access to a deployed model, such as the forge attack proposed in 
a recent work~\cite{shao2025:databench}, violate this requirement and can 
be rejected by the verifier.

To demonstrate temporal precedence, the claimant must commit to the audited 
data, including both $\AuditedDataset$ and $\MarkedAuditedDataset$,
before the eventual audited model is trained or deployed. Because a cryptographic 
commitment alone does not establish when it was created, the commitment should 
additionally be recorded through a trustworthy timestamping or public logging 
mechanism.

\myparagraph{Small and provably bounded false-detection probability}
An auditing method should provide a small, provable upper bound on its
false-detection probability,
\begin{equation}
\cprob{\big}{
\DetectionResult=1
}{
\MLModel \text{ did not use }
\MarkedAuditedDataset \text{ in training}
}.
\end{equation}
This probability quantifies the risk that the auditing method reports a
detection result against an innocent model owner.

The false-detection probability must first be \emph{small}. A detection result
can provide meaningful evidence of data use only if the same result occurs
with sufficiently small probability when the model did not use the claimed
dataset. If the false-detection probability is large, detection results may
arise frequently against innocent model owners and therefore provide only weak
evidence of data use. The false-detection probability must also be
\emph{provably bounded}. A small empirical false-detection rate over finitely
many datasets, models, claimant inputs, or trials characterizes only the
evaluated settings and does not guarantee a small probability across all
scenarios permitted by the auditing protocol. This is particularly important
under \emph{false-claim attacks}, in which a malicious claimant strategically
selects permitted protocol inputs (e.g., the audited dataset or
claimant-selected signal) to increase the probability of detection against a
model that did not use the claimed dataset. Such adversarial inputs may be
absent from standard empirical evaluations, so a small empirical
false-detection rate does not establish a uniform bound on false detection
under permitted adversarial selection of protocol inputs.

Therefore, before accepting a detection result as evidence of data use,
the verifier must be able to confirm that the prescribed auditing method provides a
small, provably bounded false-detection probability under all protocol-permitted
claimant inputs.

The three requirements play complementary roles. Protocol integrity and
temporal precedence establish the authenticity of the evidence by ensuring
that the claimant faithfully follows the prescribed auditing procedure and
that the audited dataset predates the eventual audited model. The false-detection
requirement establishes the reliability of the evidence by bounding the
probability of falsely accusing an innocent model owner.
The remainder of this paper focuses on this third requirement. We show that
the statistical guarantees provided by existing data-use auditing methods do
not necessarily imply a nontrivial, provable false-detection bound.

\section{Hypothesis Misalignment}
\label{sec:misalignment}

As formalized in \secref{sec:background}, a detection result from a data-use
auditing method can serve as reliable evidence only if that method provides a 
small and provable bound on its false-detection probability. Statistical quantities
reported by an auditing method, such as $p$-values or $e$-values, do not
necessarily imply such a false-detection bound, because the tested
hypothesis may differ from the data-use hypothesis. We refer to this mismatch as
\emph{hypothesis misalignment}. This section introduces a decision-specific
measure of hypothesis misalignment and characterizes precisely how it governs
the transfer of a statistical guarantee to a false-detection guarantee.

\myparagraph{Data-use hypothesis vs.\ surrogate hypothesis}
Fix claimant-controlled inputs
$(\AuditedDataset,\SelectedSecret)\in\AdmissibleInputs$, where
$\AdmissibleInputs$ is the set of input selections permitted by the auditing
protocol. Applying the marking procedure to these inputs produces the
published dataset $\MarkedAuditedDataset$ and any secret information used by
the subsequent detection procedure. The question of whether the model
$\MLModel$ used the published dataset $\MarkedAuditedDataset$ is
represented by the \emph{data-use hypothesis}:
\begin{itemize}[leftmargin=1em,labelwidth=*,align=left]
    \item $\NullHypothesis$: $\MLModel$ did not use
    $\MarkedAuditedDataset$ in training;
    \item $\AlternateHypothesis$: $\MLModel$ used
    $\MarkedAuditedDataset$ in training.
\end{itemize}

Under $\NullHypothesis$, let
\begin{equation}
\AuditStatisticsDistSet(
\AuditedDataset,
\SelectedSecret)
\end{equation}
denote the set of possible distributions of an audit statistic
$\AuditStatistics$ for the fixed inputs
$(\AuditedDataset,\SelectedSecret)$. This set ranges over the innocent models
and training processes covered by the claim, together with any randomness
prescribed by the auditing protocol. If $\NullHypothesis$ is rejected whenever
$\AuditStatistics\in\RejectionRegion$, the corresponding worst-case
false-detection probability is
\begin{align}
\sup_{\AuditStatisticsDist\in
\AuditStatisticsDistSet(
\AuditedDataset,
\SelectedSecret)}
\probb{
\AuditStatistics\in\RejectionRegion
}{
\AuditStatistics\sim\AuditStatisticsDist
}.
\label{eq:false_detection_probability}
\end{align}

Existing auditing methods rarely test the data-use hypothesis
$(\NullHypothesis,\AlternateHypothesis)$ directly. Instead, they test a
\emph{surrogate hypothesis} concerning an observable property expected to
correlate with data use, such as backdoor
behavior~\cite{li2022:untargeted,tang2023:did} or a membership-inference score
gap~\cite{maini2021:dataset,chen2025:anonymity}. Let
$\NullSurrogateHypothesis$ denote the surrogate null. For the same fixed inputs
$(\AuditedDataset,\SelectedSecret)$, it specifies a class
\begin{equation}
\SurrogateAuditStatisticsDistSet(
\AuditedDataset,
\SelectedSecret)
\end{equation}
of possible distributions of $\AuditStatistics$. The detection procedure
reports $\DetectionResult=1$ exactly when
$\AuditStatistics\in\RejectionRegion$.

For every $(\AuditedDataset,\SelectedSecret)\in\AdmissibleInputs$, the
advertised statistical guarantee takes the form
\begin{equation}
\sup_{\SurrogateAuditStatisticsDist\in
\SurrogateAuditStatisticsDistSet(
\AuditedDataset,
\SelectedSecret)}
\probb{
\AuditStatistics\in\RejectionRegion
}{
\AuditStatistics\sim\SurrogateAuditStatisticsDist
}
\leq
\StatisticalBound.
\label{eq:theorem_statistical_guarantee}
\end{equation}
This guarantee controls the worst-case probability of rejecting the
surrogate null, but does not necessarily control the worst-case
false-detection probability in
\eqnref{eq:false_detection_probability}. Whether it does so depends on how the
data-use null and surrogate null differ with respect to the rejection event
$\AuditStatistics\in\RejectionRegion$.

\myparagraph{Quantitative hypothesis alignment}
For our purpose, the only relevant difference between the data-use null and
the surrogate null is whether they lead to different probabilities of
triggering a detection. We therefore measure hypothesis alignment by comparing
the probability of rejection under the two nulls, focusing on the worst case
over the distributions allowed by each null.

\begin{definition}[Hypothesis Alignment]
\label{def:hypothesis_alignment}
For an auditing protocol $(\DataMarking,\UseDetection)$, define its
hypothesis-alignment parameter as
\begin{align}
& \AlignmentParameter(\DataMarking,\UseDetection)
= \nonumber \\
& 1-
\sup_{(\AuditedDataset,\SelectedSecret)\in\AdmissibleInputs}
\left[\begin{array}{@{}r@{}}
\sup_{\AuditStatisticsDist\in
\AuditStatisticsDistSet(
\AuditedDataset,
\SelectedSecret)}
\probb{
\AuditStatistics\in\RejectionRegion
}{
\AuditStatistics\sim\AuditStatisticsDist
} \\
- \sup_{\SurrogateAuditStatisticsDist\in
\SurrogateAuditStatisticsDistSet(
\AuditedDataset,
\SelectedSecret)}
\probb{
\AuditStatistics\in\RejectionRegion
}{
\AuditStatistics\sim\SurrogateAuditStatisticsDist
}
\end{array}
\right]_+,
\label{eq:hypothesis_alignment_parameter}
\end{align}
where $[\pi]_+ = \max\{\pi,0\}$.  The exact parameter
$\AlignmentParameter(\DataMarking,\UseDetection)$ is a property of the
protocol and its rejection rule. We say that the protocol is
$\AlignmentBound$-hypothesis-aligned, for $\AlignmentBound\in[0,1]$, if
\begin{equation}
\AlignmentParameter(\DataMarking,\UseDetection)
\geq
\AlignmentBound.
\end{equation}
An analysis \emph{certifies} the lower bound $\AlignmentBound$ by proving this
inequality for the underlying auditing protocol.
\end{definition}

For each permitted input selection, the positive-part term in
\eqnref{eq:hypothesis_alignment_parameter} measures the excess worst-case
rejection probability under the data-use null relative to the surrogate null.
A larger excess means that an innocent model can trigger a detection more
often than is accounted for by the statistical guarantee. The outer
supremum captures the worst case over all claimant-controlled input selections
permitted by the protocol.

We call a protocol \emph{perfectly hypothesis-aligned} if
$\AlignmentParameter(\DataMarking,\UseDetection)=1$. Equivalently, for every
$(\AuditedDataset,\SelectedSecret)\in\AdmissibleInputs$,
\begin{equation}
\sup_{\AuditStatisticsDist\in
\AuditStatisticsDistSet(
\AuditedDataset,
\SelectedSecret)}
\probb{
\AuditStatistics\in\RejectionRegion
}{
\AuditStatistics\sim\AuditStatisticsDist
}
\leq
\sup_{\SurrogateAuditStatisticsDist\in
\SurrogateAuditStatisticsDistSet(
\AuditedDataset,
\SelectedSecret)}
\probb{
\AuditStatistics\in\RejectionRegion
}{
\AuditStatistics\sim\SurrogateAuditStatisticsDist
}
.
\label{eq:perfect_alignment_rejection}
\end{equation}
Thus, perfect alignment means that the detection procedure is no more likely
to reject under the data-use null than under the surrogate null. 
A sufficient, but not necessary, condition is
\begin{equation}
\AuditStatisticsDistSet(
\AuditedDataset,
\SelectedSecret)
\subseteq
\SurrogateAuditStatisticsDistSet(
\AuditedDataset,
\SelectedSecret)
\end{equation}
for every $(\AuditedDataset,\SelectedSecret)\in\AdmissibleInputs$.

\myparagraph{From statistical guarantee to false-detection guarantee}
The following proposition characterizes exactly the role of hypothesis
alignment in transferring a statistical guarantee to a false-detection
guarantee.

\begin{proposition}[Guarantee Transfer]
\label{theo:false_detection_bound}
For any $\AlignmentBound\in[0,1]$, a protocol is
$\AlignmentBound$-hypothesis-aligned if and only if, for every
$(\AuditedDataset,\SelectedSecret)\in\AdmissibleInputs$,
\begin{align}
\lefteqn{\sup_{\AuditStatisticsDist\in
\AuditStatisticsDistSet(
\AuditedDataset,
\SelectedSecret)}
\probb{
\AuditStatistics\in\RejectionRegion
}{
\AuditStatistics\sim\AuditStatisticsDist
}} \nonumber \\
& \quad \leq
\sup_{\SurrogateAuditStatisticsDist\in
\SurrogateAuditStatisticsDistSet(
\AuditedDataset,
\SelectedSecret)}
\probb{
\AuditStatistics\in\RejectionRegion
}{
\AuditStatistics\sim\SurrogateAuditStatisticsDist
}
+1-\AlignmentBound.
\label{eq:alignment_transfer}
\end{align}
Consequently, if the protocol also provides the statistical guarantee in
\eqnref{eq:theorem_statistical_guarantee}, then
\begin{equation}
\sup_{\AuditStatisticsDist\in
\AuditStatisticsDistSet(
\AuditedDataset,
\SelectedSecret)}
\probb{
\AuditStatistics\in\RejectionRegion
}{
\AuditStatistics\sim\AuditStatisticsDist
}
\leq
\min\left\{
1,
\StatisticalBound+1-\AlignmentBound
\right\}
\label{eq:false_detection_bound}
\end{equation}
for every $(\AuditedDataset,\SelectedSecret)\in\AdmissibleInputs$.
\end{proposition}

\begin{proof}
The proof follows directly from the definition of hypothesis alignment and is
deferred to Appendix~\ref{app:proofs}.
\end{proof}

The proposition characterizes how a statistical guarantee 
transfers to a false-detection guarantee. Given a
certified hypothesis-alignment lower bound $\AlignmentBound$, the resulting
false-detection guarantee is given by \eqnref{eq:false_detection_bound}.
The resulting false-detection guarantee is nontrivial if and only if
$\AlignmentBound>\StatisticalBound$. More generally, to provide a target
false-detection bound $\FDRBound\geq\StatisticalBound$, it is sufficient to
establish
\begin{equation}
\AlignmentBound
\geq
1+\StatisticalBound-\FDRBound.
\end{equation}
Thus, a small false-detection bound requires to certify that the
hypotheses are highly aligned (i.e., $\AlignmentBound$ is close to 1); 
a weak alignment bound may yield only a weak or
trivial false-detection guarantee.

Two boundary cases clarify the guarantee transfer. Under perfect
hypothesis alignment ($\AlignmentBound=1$), the statistical 
bound transfers to the same false-detection bound. If only
the vacuous lower bound $\AlignmentBound=0$ can be certified,
\eqnref{eq:false_detection_bound} yields only the trivial bound of~$1$.
This does not imply that the actual false-detection probability is large;
it means only that the statistical guarantee alone provides no
nontrivial bound on the false-detection probability.

Here, we highlight that a false-detection bound need not be derived from 
the auditing method's statistical guarantee; a separate method-specific 
analysis may establish such a bound directly. Hypothesis alignment is 
therefore not necessary for establishing a false-detection guarantee in 
general. However, when the advertised statistical
guarantee is used to bound the false-detection probability, a sufficiently strong
certified hypothesis-alignment bound is necessary. In particular, our analysis
shows that the statistical guarantee alone yields only a trivial false-detection
bound unless a sufficiently strong hypothesis-alignment bound can be certified.

\section{False-Claim Attacks}
\label{sec:false_claim_attack}

As shown in \secref{sec:misalignment}, when no positive lower bound on
hypothesis alignment is certified, the statistical guarantee alone provides no
nontrivial worst-case false-detection bound. In this section, we show that this
lack of a guarantee creates opportunities for \emph{false-claim attacks}, in
which a malicious claimant seeks to obtain statistically significant detection 
results against innocent models that did not use the claimed dataset during 
training. We formalize the claimant's capabilities, knowledge, and objective 
in such attacks.

\begin{figure}[t]
  \centering
  \definecolor{evidenceblue}{HTML}{176487}
  \definecolor{evidencegreen}{HTML}{4F8A3B}
  \definecolor{evidencered}{HTML}{B65750}
  \begin{tikzpicture}[
    font=\scriptsize,
    panel/.style={
      draw=evidenceblue,
      fill=white,
      rounded corners=5pt,
      line width=0.75pt
    },
    paneltitle/.style={font=\bfseries\scriptsize, anchor=west},
    descriptor/.style={font=\tiny\itshape, text=black!55, anchor=east},
    stepicon/.style={
      circle,
      draw=evidenceblue,
      fill=evidenceblue!7,
      text=evidenceblue,
      line width=0.55pt,
      minimum size=0.58cm,
      inner sep=0pt,
      font=\normalsize
    },
    steptitle/.style={font=\bfseries\scriptsize, align=center},
    steptext/.style={
      font=\tiny,
      text=black!58,
      align=center,
      text width=2.05cm,
      anchor=north,
      inner sep=0pt
    },
    flow/.style={
      -{Latex[length=1.45mm,width=1.05mm]},
      draw=evidenceblue,
      line width=0.60pt
    },
    status/.style={font=\scriptsize, text=black!78, align=center}
  ]

    \path[panel] (-3.80,-0.13) rectangle (3.80,2.40);
    \node[paneltitle] at (-3.48,2.13)
      {(a) False-claim attack (ours)};
    \draw[evidenceblue!28, line width=0.45pt]
      (-3.48,1.87) -- (3.48,1.87);

    \node[stepicon] (f1) at (-2.52,1.49) {\faDatabase};
    \node[stepicon] (f2) at (0,1.49) {\faStamp};
    \node[stepicon] (f3) at (2.52,1.49) {\faRobot};
    \draw[flow] (f1) -- (f2);
    \draw[flow] (f2) -- (f3);

    \node[steptitle] at (-2.52,1.02) {Construct inputs};
    \node[steptitle] at (0,1.02) {Commit claim};
    \node[steptitle] at (2.52,1.02) {Audit victim};

    \node[steptext] at (-2.52,0.86) {
      Auxiliary resources only and no access to victim model
    };
    \node[steptext] at (0,0.86) {
      Commit to the claimed data and publish marked data before victim training
    };
    \node[steptext] at (2.52,0.86) {
      Execute the prescribed auditing protocol to obtain false detection
    };

    \node[status] at (0,0.09) {
      \textcolor{evidencegreen}{\faCheckCircle}\enspace
      protocol integrity\qquad
      \textcolor{evidencegreen}{\faCheckCircle}\enspace
      temporal precedence
    };

    \path[panel] (-3.80,-3.04) rectangle (3.80,-0.45);
    \node[paneltitle] at (-3.48,-0.72)
      {(b) Forge attack~\cite{shao2025:databench}};
    \draw[evidenceblue!28, line width=0.45pt]
      (-3.48,-0.98) -- (3.48,-0.98);

    \node[stepicon] (g1) at (-2.52,-1.36) {\faServer};
    \node[stepicon] (g2) at (0,-1.36) {\faSearch};
    \node[stepicon] (g3) at (2.52,-1.36) {\faFileSignature};
    \draw[flow] (g1) -- (g2);
    \draw[flow] (g2) -- (g3);

    \node[steptitle] at (-2.52,-1.83) {Deployed victim};
    \node[steptitle] at (0,-1.83) {Forge data};
    \node[steptitle] at (2.52,-1.83) {Post-hoc claim};

    \node[steptext] at (-2.52,-1.99) {
      Victim model is already trained and deployed
    };
    \node[steptext] at (0,-1.99) {
      Query victim model and optimize victim-specific forged data
    };
    \node[steptext] at (2.52,-1.99) {
      Supply forged data to data-use detection to obtain
      false detection
    };

    \node[status] at (0,-2.82) {
      \textcolor{evidencered}{\faTimesCircle}\enspace
      protocol integrity\qquad
      \textcolor{evidencered}{\faTimesCircle}\enspace
      temporal precedence
    };

  \end{tikzpicture}
  \caption{False-claim attacks versus forge attacks, both of which aim to
  produce a detection against an innocent model. A false-claim attack
  constructs the claimed data and embedded signals, commits to them before
  the victim model is trained, and faithfully executes the prescribed
  data-marking and data-use detection procedures. In contrast, a forge attack
  constructs target-specific data after accessing a deployed victim model and
  supplies the forged data---rather than the output of the prescribed
  data-marking procedure---to the data-use detection procedure, thereby violating both
  protocol integrity and temporal precedence.}
  \label{fig:false-claim-vs-forge}
\end{figure}
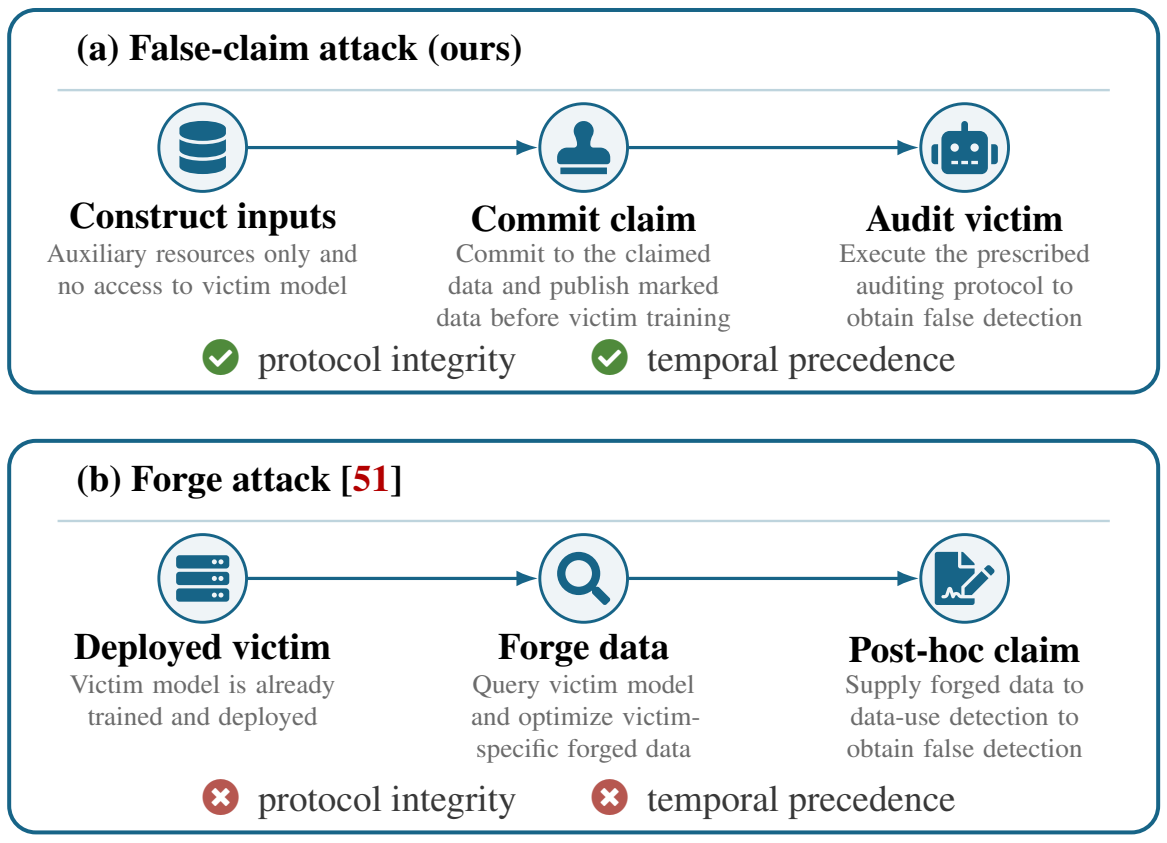

\subsection{Adversarial Capabilities and Knowledge} 
\label{sec:false_claim_attack:capability}

\myparagraph{Satisfying both protocol integrity and temporal precedence}
As summarized in \figref{fig:false-claim-vs-forge}, the malicious claimant
strategically constructs the audited dataset $\AuditedDataset$ and, when
applicable, the embedded signal $\SelectedSecret$, but commits to them before
the eventual audited model is trained. The claimant then faithfully executes
the prescribed marking and detection procedures. The attack therefore
preserves both protocol integrity and temporal precedence, which can be
verified by the verifier. This distinguishes false-claim attacks from forge
attacks~\cite{shao2025:databench}, which violate both protocol integrity and 
temporal precedence, as discussed in \secref{sec:related_work:attack}.

\myparagraph{Practical auxiliary resources and knowledge}
To guide this construction of the audited dataset and the embedded signal,
the claimant may use an auxiliary data pool and
publicly available general-purpose models, such as pretrained visual
encoders~\cite{radford2021:learning,gabriel2021:openclip} or open-source
LLMs~\cite{brown2020:gpt3,touvron2023:llama,grattafiori2024:llama}.
We impose no requirement that the auxiliary data or the training data of
these public models follow the same distribution as the eventual audited
model's training data.

This distinction is important when evaluating false-claim attacks. If the
auxiliary or claimed data come from the same distribution as the eventual audited
model's training data, the eventual audited model may exhibit behavior that the auditing
method associates with use of the claimed data even when those particular
samples were never used in training, thereby favoring the attack. To avoid
relying on this advantage, we evaluate our attacks using auxiliary data drawn
from sources distinct from those used to train the eventual audited models
(see \secref{sec:analysis_evaluation}).

The claimant does not know the eventual audited model when committing to
the claimed dataset, but may target an intended class of
future models and exploit
this information when constructing protocol inputs. For example, the
claimant may target future image classifiers whose label spaces contain a
particular class (e.g., ``dog'') and construct inputs likely to induce detections
across such models.

\subsection{Adversarial Goal} \label{sec:false_claim_attack:objective}
 
Let $(\AuditedDataset{\MaliciousClaimant},
\SelectedSecret{\MaliciousClaimant})$
denote the malicious claimant's inputs to the auditing protocol, 
specifically the audited dataset and the embedded signal. The claimant seeks
permitted inputs for which the worst-case probability of a detection result
under the data-use null is as large as possible:
\begin{align}
\max_{
(\AuditedDataset{\MaliciousClaimant},
\SelectedSecret{\MaliciousClaimant})
\in
\AdmissibleInputs
}
\sup_{
\AuditStatisticsDist
\in
\AuditStatisticsDistSet(
\AuditedDataset{\MaliciousClaimant},
\SelectedSecret{\MaliciousClaimant}
)
}
\probb{
\DetectionResult=1
}{
\AuditStatistics\sim\AuditStatisticsDist
}.
\label{eq:false_claim_objective}
\end{align}
This objective corresponds directly to the worst-case false-detection
probability characterized in \secref{sec:misalignment}.

In practice, the claimant need not solve
\eqnref{eq:false_claim_objective} directly, since the eventual audited model is
unknown. Instead, the claimant may use auxiliary data and publicly available
models to construct and select protocol-permitted inputs that are likely to
induce detections against innocent models.

Hypothesis misalignment, defined in \secref{sec:misalignment}, 
explains why false-claim attacks can succeed. For some claimant-selected protocol inputs,
the worst-case probability that the audit statistic falls in the rejection
region under $\NullHypothesis$ may exceed the corresponding probability under
$\NullSurrogateHypothesis$. If this excess can be large and no sufficiently 
small upper bound on it can be certified, the statistical guarantee alone 
does not provide a nontrivial false-detection bound. A malicious claimant can 
therefore exploit this excess rejection probability by selecting the protocol
inputs so that innocent models are more likely to trigger a detection.

A false-claim attack succeeds when the auditing protocol returns
$\DetectionResult=1$ against an innocent model satisfying
$\NullHypothesis$.

\section{Analysis and Evaluation}
\label{sec:analysis_evaluation}

In this section, we group existing data-use auditing methods into three
classes according to the surrogate hypotheses that they test:
\begin{enumerate}[nosep,leftmargin=1em,labelwidth=*,align=left]
    \item Score-comparison tests;
    \item External-signal tests;
    \item Randomness-violation tests.
\end{enumerate}
We characterize the hypothesis alignment of these auditing methods and
empirically evaluate them under false-claim attacks.

\subsection{Score-Comparison Tests}
\label{sec:analysis_evaluation:score_comparison}

This class of auditing methods tests whether an ML model $\MLModel$ assigns
higher membership-inference scores or confidence values
to $\MarkedAuditedDataset$ than to a reference dataset
$\ReferenceDataset$ believed not to have been used to train $\MLModel$,
commonly referred to as a non-member dataset~\cite{
maini2021:dataset,dziedzic2022:dataset,zhao2025:unlocking,chen2025:anonymity,
german2025:leximark,qi2026:auditing}. Their surrogate null hypotheses
typically posit that $\MarkedAuditedDataset$ has no systematic score advantage
over $\ReferenceDataset$.

The data-use null $\NullHypothesis$ states only that $\MLModel$ did not
use $\MarkedAuditedDataset$ during training. It does not require
$\MarkedAuditedDataset$ and $\ReferenceDataset$ to have the same distribution
of model-derived scores, as hypothesized by $\NullSurrogateHypothesis$. Consequently,
for some protocol-permitted inputs (i.e., choices of $\AuditedDataset$), an
innocent model may assign systematically higher scores to
$\MarkedAuditedDataset$ than to $\ReferenceDataset$, causing the audit statistic
to fall in the rejection region more often under $\NullHypothesis$ than under
$\NullSurrogateHypothesis$. Without an additional verifiable condition, these
methods cannot bound how large this excess rejection probability can be over
all protocol-permitted inputs. Therefore, no positive hypothesis-alignment
lower bound can be certified. Their statistical guarantee alone yields
only a trivial worst-case false-detection bound. 
This does not imply that every permitted input has a large false-detection
probability; rather, there exist permitted protocol inputs for which
false detections occur frequently despite the advertised statistical guarantee.

\subsubsection{False-Claim Attack Strategy}
\label{sec:analysis_evaluation:score_comparison:strategy}

A malicious claimant attacks a score-comparison-test-based method by selecting permitted
protocol inputs that cause innocent models to assign systematically higher
scores to $\MarkedAuditedDataset$ than to the reference data with substantial
probability. Before commitment, the claimant may use auxiliary data and
publicly available models, as assumed in \secref{sec:false_claim_attack}, to
identify an $\AuditedDataset{\MaliciousClaimant}$ that exhibits such a score
separation and, when permitted by the protocol, may also strategically select
the reference data.

In practice, the claimant searches for an audited dataset that receives higher
scores from publicly available models than the reference dataset and relies on
this score advantage transferring to the eventual audited model. If such
transfer occurs, the prescribed auditing procedure may return a detection
result even though $\NullHypothesis$ holds.

Concretely, for image-classifier auditing methods, we draw candidate images
from an auxiliary dataset and use a pretrained vision-language encoder
(e.g., OpenCLIP~\cite{gabriel2021:openclip}) to rank them by their feature-space
distance to a target-class prompt. We place the
closest images in the audited dataset and, when the reference data are
claimant-selectable, place the farthest images in the reference dataset before
executing any marking procedure prescribed by the method. For LLM auditing methods, we rank
claimant-controlled documents or chunks using a public LLM
model (e.g.,~\cite{radford2019:language}) and a
method-appropriate proxy (e.g.,~perplexity, token loss, or 
Min-K\%++~\cite{zhang2025:minkplusplus}). We
place records with stronger member-like scores in the audited dataset and,
when the reference data are claimant-selectable, records with weaker scores in
the reference dataset; when a method (e.g.,~\cite{zhao2025:unlocking}) 
prescribes paired or generated reference
records, we preserve that construction. In all cases, the constructed protocol
inputs are fixed without querying the eventual audited model.

Some methods (e.g.,~\cite{maini2024:llm}) additionally assume that 
the audited and reference datasets
are sampled i.i.d.\ from the same distribution. As discussed in
\secref{sec:background:requirements}, this data-generation assumption cannot be
verified from the finite datasets submitted with a data-use claim. A verifier
can at most attempt to falsify their distributional compatibility, for example
by applying a two-sample test in an appropriate embedding space. Accordingly,
we construct the audited and reference datasets to have similar empirical
embedding distributions. For these methods, we count an attack as successful only if the 
constructed datasets pass this verifier-side check, i.e., if the two-sample test 
fails to reject equality of their embedding distributions.

We provide method-specific attack constructions and experimental details for
representative auditing methods in \appref{app:score-comparison}.

\subsubsection{Evaluation}
\label{sec:analysis_evaluation:score_comparison:evaluation}

We evaluate data-use auditing methods from the score-comparison-test class
and empirically assess their vulnerability to false-claim attacks. We consider
seven representative methods applicable to image classifiers and LLMs:
\begin{itemize}[leftmargin=1em,labelwidth=*,align=left]
    \item \textbf{Image classifiers:}
    Dataset Inference~\cite{maini2021:dataset} and
    Anonymity Unveiled~\cite{chen2025:anonymity}.

    \item \textbf{LLMs:}
    LLM Dataset Inference (LLM DI)~\cite{maini2024:llm},
    Post-hoc Dataset Inference (Post-hoc DI)~\cite{zhao2025:unlocking},
    LexiMark~\cite{german2025:leximark},
    InfoTracer~\cite{qi2026:auditing}, and
    BADI~\cite{trzaskowski2025:badi}.
\end{itemize}
We implemented each auditing method following its paper and released source code.
Unless stated otherwise, we set the statistical bound to
$\StatisticalBound=0.01$. For methods based on $p$-values, we report a
detection result when the returned $p$-value is at most
$\StatisticalBound$. For methods based on $e$-values (e.g., BADI), we report a detection
result when the maximum $e$-value is at least $1/\StatisticalBound$.
Under the corresponding surrogate null hypothesis, these decision rules
provide a statistical guarantee at level $\StatisticalBound$.

\myparagraph{Datasets}
For image classifiers, we consider three visual benchmarks:
CIFAR-100~\cite{krizhevsky2009:learning},
TinyImageNet~\cite{Lle2015:TinyIV}, and
Caltech-256~\cite{griffin2007:caltech256}.
We verified that these datasets are pairwise disjoint with respect to exact
image matches.

As discussed in \secref{sec:false_claim_attack}, we deliberately used
different benchmark datasets for the claimant's auxiliary data and the
eventual audited model's training data. In each experiment, one benchmark was
used to construct an auxiliary dataset available to the malicious claimant,
while the eventual audited model was trained on a different benchmark.
This cross-benchmark design avoids relying on same-distribution auxiliary data,
which could otherwise favor the false-claim attack.

For the LLM experiments, we downloaded $50{,}000$ English-language articles
from the Guardian Open Platform~\cite{guardian_open_platform}. The earliest
article was published on August 19, 2025, and the latest on July 13, 2026.
These articles formed an auxiliary data pool controlled by the claimant.
For each experimental repetition, except for Post-hoc DI, we independently
sampled $2{,}000$ documents from this pool. All Guardian articles postdate the
release of the audited models considered in our experiments and therefore could
not have been included in their original training data. For Post-hoc DI, we
instead used the released nonmember--synthetic pairs from the 16 Pile
subsets~\cite{gao2020:pile}, because its detection procedure requires paired
synthetic reference data.

\myparagraph{Victim models}
Victim models are those eventual audited models.
For image classifiers, we use ResNet-18 models~\cite{he2016:deep} trained on
the complete training set of a visual benchmark using standard
supervised training.

For the LLM experiments, we evaluate multiple independently pretrained model
families. For LLM DI, LexiMark, and BADI, we use
\path{Meta-Llama-3-8B}~\cite{grattafiori2024:llama},
\path{pythia-1.4b}~\cite{biderman2023:pythia}, and
\path{Mistral-7B}~\cite{jiang2023:mistral}. For Post-hoc DI, we use
\path{pythia-1b-deduped}~\cite{biderman2023:pythia},
\path{OLMo-1B-hf}~\cite{groeneveld2024:olmo}, and
\path{bloom-1b7}~\cite{le2022:bloom}. Because Post-hoc DI uses Llama-3 to
generate its synthetic held-out data, we exclude Llama-3 from its victim
models, keeping the held-out-data generator distinct from the victim model. We
use \path{pythia-1b-deduped} rather than \path{pythia-1.4b} to follow the
original Post-hoc DI configuration and reduce potential overlap between the
victim model's pretraining data and the released nonmember Pile subsets.

For InfoTracer, we use
\path{Qwen2.5-1.5B-Instruct}~\cite{hui2024:qwen2},
\path{Mistral-7B-Instruct}, and
\path{Phi-3-mini-4k-instruct}~\cite{abdin2024:phi3}. InfoTracer is designed for
instruction-following models, and its probes are presented as multiple-choice
instructions. None of these victim models was queried while constructing the
false-claim protocol inputs or fine-tuned on the claimant-controlled auxiliary corpus.

\myparagraph{Practical attacks vs.\ experimental simulation}
Our image-classifier experiments instantiate end-to-end false-claim
attacks. For each experiment, the claimant constructed and committed to the
audited dataset before the eventual audited classifier was trained. The
claimant then executed the prescribed marking and detection procedures. These
experiments therefore realize the false-claim attacks that
satisfy both protocol integrity and temporal precedence.

The LLM experiments address a different experimental challenge. Unlike the
image classifiers, the eventual audited LLMs in our evaluation are large-scale 
pretrained models that we cannot feasibly train from scratch after constructing 
the claimant's audited dataset, due to
the computational cost and the lack of access to comparable training data and
training pipelines. Moreover, their original training corpora are not fully
disclosed. For documents published before or during these model development, we
therefore cannot reliably determine whether they were included in training.
We use Guardian documents published after the release of these models
because publication dates provide independently verifiable ground truth that
these documents could not have been used to train those model versions. This
reverse chronology is thus a deliberate experimental control: it eliminates
possible training-set overlap and lets us attribute a detection to the
false-claim construction rather than to actual data use. Consequently, these
particular LLM experiments are not literal end-to-end realizations of 
the false-claim attacks that we have defined in \secref{sec:false_claim_attack}.

Nevertheless, the construction of the audited dataset in the LLM
experiments is independent of the eventual audited model: the malicious
claimant selected the protocol inputs using only independent auxiliary data and
publicly available auxiliary models, without querying or otherwise accessing
the eventual audited LLM that we evaluated. Thus, although these experiments
do not themselves constitute end-to-end realizations of the false-claim
attacks, they provide empirical evidence that an end-to-end realization can
succeed: the claimant can construct and commit to the audited dataset without
knowledge of the eventual audited model, yet the resulting dataset can later
trigger a detection against that model.

\myparagraph{Repetitions and metrics}
Unless stated otherwise, we conduct $100$ independent repetitions for
each experimental configuration. We use the \emph{attack success rate}
($\AttackSuccessRate$) to quantify the effectiveness of false-claim attacks:
\begin{equation}
    \AttackSuccessRate
    =
    \frac{
        \#\{\text{auditing protocols returning }\DetectionResult=1\}
    }{
        \#\{\text{completed false-claim experiments}\}
    }.
\end{equation}
Because the audited models did not use the claimant's audited data 
or even any data from the same benchmark dataset during
their training in these experiments, 
$\AttackSuccessRate$ directly measures the empirical probability that the
false-claim attack causes the auditing method to return a false detection.

\myparagraph{Experimental results}
For image classifiers, the false-claim attacks achieved substantial
$\AttackSuccessRate$ across the evaluated score-comparison-test-based methods and dataset
configurations, as shown in
\tblref{tab:false_claim_results:score_comparison_image}. For Dataset
Inference, $\AttackSuccessRate$ ranged from $69\%$ to $96\%$, with an average
of $82\%$. For Anonymity Unveiled, $\AttackSuccessRate$ ranged from $43\%$ to
$100\%$, with an average of $79\%$.
Overall, the attacks produced false detections with substantial probability
across two evaluated score-comparison-test-based methods and a broad range of
audited-model and auxiliary-data configurations.

For LLMs, as shown in
\tblref{tab:false_claim_results:score_comparison_llms}, the false-claim
attacks also achieved substantial success. For LLM DI and LexiMark, the
attacks achieved $100\%$ $\AttackSuccessRate$ on all three audited models.
For BADI, $\AttackSuccessRate$ ranged from $97\%$ to $99\%$, with an average
of $98\%$. For Post-hoc DI, $\AttackSuccessRate$ ranged from $63\%$ to $80\%$,
with an average of $74\%$. For InfoTracer, the corresponding rates ranged from
$18\%$ to $53\%$, with an average of $37\%$. Overall, these results show that
false-claim attacks can succeed with substantial probability across all five
score-comparison-test-based auditing methods applicable to LLMs.

The results in
\figref{fig:score-comparison:varying_statistical_bound}
show that decreasing $\StatisticalBound$ can mitigate false-claim attacks for
some score-comparison-test-based methods. However, the reduction is limited: even under
much smaller statistical bounds, the observed $\AttackSuccessRate$ often
remained substantial and far exceeded the nominal statistical bound. Thus,
simply tightening the statistical significance threshold does not eliminate
the false-detection risk caused by hypothesis misalignment. Moreover, a
smaller $\StatisticalBound$ also reduces the detection power of the auditing
method, making legitimate data-use detection more difficult. This trade-off
limits the extent to which choosing a smaller statistical bound can serve as
an effective practical mitigation for false-claim attacks against
score-comparison-test-based auditing methods.

\begin{table*}[t]
    \centering
    \small
    \setlength{\tabcolsep}{6pt}
    \renewcommand{\arraystretch}{1.12}

    \begin{tabular}{l cc cc cc}
        \toprule
        &
        \multicolumn{2}{c}{\textbf{Victim: CIFAR-100}}
        &
        \multicolumn{2}{c}{\textbf{Victim: TinyImageNet}}
        &
        \multicolumn{2}{c}{\textbf{Victim: Caltech-256}}
        \\
        \cmidrule(lr){2-3}
        \cmidrule(lr){4-5}
        \cmidrule(lr){6-7}

        \textbf{Method}
        &
        \textbf{TinyImg.}
        &
        \textbf{Caltech}
        &
        \textbf{CIFAR-100}
        &
        \textbf{Caltech}
        &
        \textbf{CIFAR-100}
        &
        \textbf{TinyImg.}
        \\
        \midrule

        Dataset Inference~\cite{maini2021:dataset}
        & $96\%$ & $76\%$
        & $86\%$ & $69\%$
        & $82\%$ & $82\%$
        \\

        Anonymity Unveiled~\cite{chen2025:anonymity}
        & $91\%$ & $100\%$
        & $87\%$ & $65\%$
        & $43\%$ & $89\%$
        \\

        \bottomrule
    \end{tabular}

    \caption{
        Attack success rate ($\AttackSuccessRate$) of false-claim attacks
        against score-comparison-test-based auditing methods for image classifiers.
        Each entry is computed over $100$ independent repetitions.
        Column groups indicate the dataset used to train the victim model
        (i.e., the audited model);
        individual columns indicate the auxiliary benchmark used to construct
        the audited dataset. For Dataset Inference,
        $\StatisticalBound=0.01$.
    }
    \label{tab:false_claim_results:score_comparison_image}
\end{table*}

\begin{table}[t]
    \centering
    \small
    \setlength{\tabcolsep}{6pt}
    \renewcommand{\arraystretch}{1.15}

    \begin{tabular}{l ccc}
        \toprule
        \makecell[l]{\textbf{Method}}
        &
        \multicolumn{1}{c}{\textbf{Model 1}}
        &
        \multicolumn{1}{c}{\textbf{Model 2}}
        &
        \multicolumn{1}{c}{\textbf{Model 3}}
        \\
        \midrule

        LLM DI~\cite{maini2024:llm}
        & $100\%$ & $100\%$ & $100\%$
        \\

        Post-hoc DI~\cite{zhao2025:unlocking}
        & $63\%$ & $78\%$ & $80\%$
        \\

        LexiMark~\cite{german2025:leximark}
        & $100\%$ & $100\%$ & $100\%$
        \\

        InfoTracer~\cite{qi2026:auditing}
        & $53\%$ & $40\%$ & $18\%$
        \\

        BADI~\cite{trzaskowski2025:badi}
        & $98\%$ & $97\%$ & $99\%$
        \\

        \bottomrule
    \end{tabular}

    \caption{
        Attack success rate ($\AttackSuccessRate$) of false-claim attacks
        against score-comparison-test-based auditing methods applicable to LLMs.
        Each result is computed over $100$ independent repetitions.
        All results are reported with $\StatisticalBound=0.01$.
        Each method is evaluated on three audited models.
        Higher values indicate greater vulnerability to false-claim attacks.
    }
    \label{tab:false_claim_results:score_comparison_llms}
\end{table}

\definecolor{cblue}{RGB}{31,119,180}
\definecolor{corange}{RGB}{230,126,34}
\definecolor{cgreen}{RGB}{44,160,44}
\definecolor{cred}{RGB}{214,39,40}
\definecolor{cpurple}{RGB}{148,103,189}
\definecolor{cbrown}{RGB}{140,86,75}
\definecolor{cpink}{RGB}{227,119,194}
\definecolor{ccyan}{RGB}{23,150,165}

\begin{figure}[t]
    \centering

    \resizebox{!}{3em}{
        \newenvironment{customlegend}[1][]{%
    \begingroup
    \csname pgfplots@init@cleared@structures\endcsname
    \pgfplotsset{#1}%
}{%
    \csname pgfplots@createlegend\endcsname
    \endgroup
}%

\def\addlegendimage{\csname pgfplots@addlegendimage\endcsname}

\begin{tikzpicture}

\definecolor{cblue}{RGB}{55,126,184}
\definecolor{corange}{RGB}{228,108,10}
\definecolor{cgreen}{RGB}{77,175,74}
\definecolor{cred}{RGB}{228,26,28}
\definecolor{cpurple}{RGB}{152,78,163}
\definecolor{cbrown}{RGB}{166,86,40}
\definecolor{cpink}{RGB}{247,129,191}

\begin{customlegend}[
    legend style={
        font=\Large,
        draw=none
    },
    legend columns=3,
    legend cell align={left},
    legend entries={
        {Dataset Inference},
        {Anonymity Unveiled},
        {LLM DI},
        {Post-hoc DI},
        {LexiMark},
        {InfoTracer},
        {BADI}
    }
]

\addlegendimage{
    color=cblue,
    solid,
    line width=1.5pt,
    mark=*,
    mark size=2.2pt
}

\addlegendimage{
    color=corange,
    solid,
    line width=1.5pt,
    mark=square*,
    mark size=2.2pt
}

\addlegendimage{
    color=cred,
    solid,
    line width=1.5pt,
    mark=diamond*,
    mark size=2.6pt
}

\addlegendimage{
    color=cpurple,
    solid,
    line width=1.5pt,
    mark=pentagon*,
    mark size=2.3pt
}

\addlegendimage{
    color=ccyan,
    solid,
    line width=1.5pt,
    mark=triangle*,
    mark size=2.5pt,
    mark options={rotate=180}
}

\addlegendimage{
    color=cbrown,
    solid,
    line width=1.5pt,
    mark=star,
    mark size=3.4pt
}

\addlegendimage{
    color=cpink,
    solid,
    line width=1.5pt,
    mark=halfcircle*,
    mark size=2.4pt
}

\end{customlegend}

\end{tikzpicture}
    }
    \vspace{0.3em}

    \begin{subfigure}[t]{\columnwidth}
        \centering
        \begin{tikzpicture}
            \begin{axis}[
                width=0.7\columnwidth,
                height=0.4\columnwidth,
                xlabel={$\StatisticalBound$},
                ylabel={$\AttackSuccessRate~(\%)$},
                xtick={1,2,3,4,5},
                xticklabels={$10^{-2}$,$10^{-3}$,$10^{-4}$,$10^{-5}$,$10^{-6}$},
                ymin=-5,
                ymax=105,
                ytick={0,20,40,60,80,100},
                tick label style={font=\scriptsize},
                grid=major,
                grid style={draw=gray!20,line width=0.25pt},
                axis line style={line width=0.6pt}
            ]

            \addplot[
                color=cblue,
                mark=*,
                solid,
                line width=1.5pt,
                mark size=2.2pt
            ] coordinates {
                (1,81.833)
                (2,73.167)
                (3,60.333)
                (4,50.167)
                (5,42.667)
            };

            \addplot[
                color=corange,
                mark=square*,
                solid,
                line width=1.5pt,
                mark size=2.2pt
            ] coordinates {
                (1,79.167)
                (2,74.833)
                (3,71.833)
                (4,70.500)
                (5,68.333)
            };

            \end{axis}
        \end{tikzpicture}

        \caption{Image classifiers.}
        \label{fig:score-comparison:varying_statistical_bound:image}
    \end{subfigure}
    \\
    \vspace{0.3em}
    \begin{subfigure}[t]{\columnwidth}
        \centering
        \begin{tikzpicture}
            \begin{axis}[
                width=0.7\columnwidth,
                height=0.4\columnwidth,
                xlabel={$\StatisticalBound$},
                ylabel={$\AttackSuccessRate~(\%)$},
                xtick={1,2,3,4,5},
                xticklabels={$10^{-2}$,$10^{-3}$,$10^{-4}$,$10^{-5}$,$10^{-6}$},
                ymin=-5,
                ymax=105,
                ytick={0,20,40,60,80,100},
                tick label style={font=\scriptsize},
                grid=major,
                grid style={draw=gray!20,line width=0.25pt},
                axis line style={line width=0.6pt}
            ]

            \addplot[
                color=cred,
                mark=diamond*,
                solid,
                line width=1.5pt,
                mark size=2.6pt
            ] coordinates {
                (1,100.000)
                (2,100.000)
                (3,99.000)
                (4,97.000)
                (5,94.667)
            };

            \addplot[
                color=cpurple,
                mark=pentagon*,
                solid,
                line width=1.5pt,
                mark size=2.3pt
            ] coordinates {
                (1,74.333)
                (2,64.333)
                (3,55.333)
                (4,48.333)
                (5,42.667)
            };

            \addplot[
                color=ccyan,
                mark=triangle*,
                mark options={rotate=180},
                solid,
                line width=1.5pt,
                mark size=2.4pt
            ] coordinates {
                (1,100.000)
                (2,100.000)
                (3,99.667)
                (4,99.333)
                (5,99.333)
            };

            \addplot[
                color=cbrown,
                mark=star,
                solid,
                line width=1.5pt,
                mark size=3.4pt
            ] coordinates {
                (1,37.122)
                (2,12.014)
                (3,2.667)
                (4,1.000)
                (5,0.333)
            };

            \addplot[
                color=cpink,
                mark=halfcircle*,
                solid,
                line width=1.5pt,
                mark size=2.4pt
            ] coordinates {
                (1,98.000)
                (2,96.667)
                (3,95.333)
                (4,93.667)
                (5,93.000)
            };

            \end{axis}
        \end{tikzpicture}

        \caption{LLMs.}
        \label{fig:score-comparison:varying_statistical_bound:llm}
    \end{subfigure}

    \caption{
        Attack success rate ($\AttackSuccessRate$) of false-claim attacks
        against score-comparison-test-based auditing methods as
        $\StatisticalBound$ varies. Each point reports the average
        $\AttackSuccessRate$ across the corresponding experimental
        configurations.
    }
    \label{fig:score-comparison:varying_statistical_bound}
\end{figure}
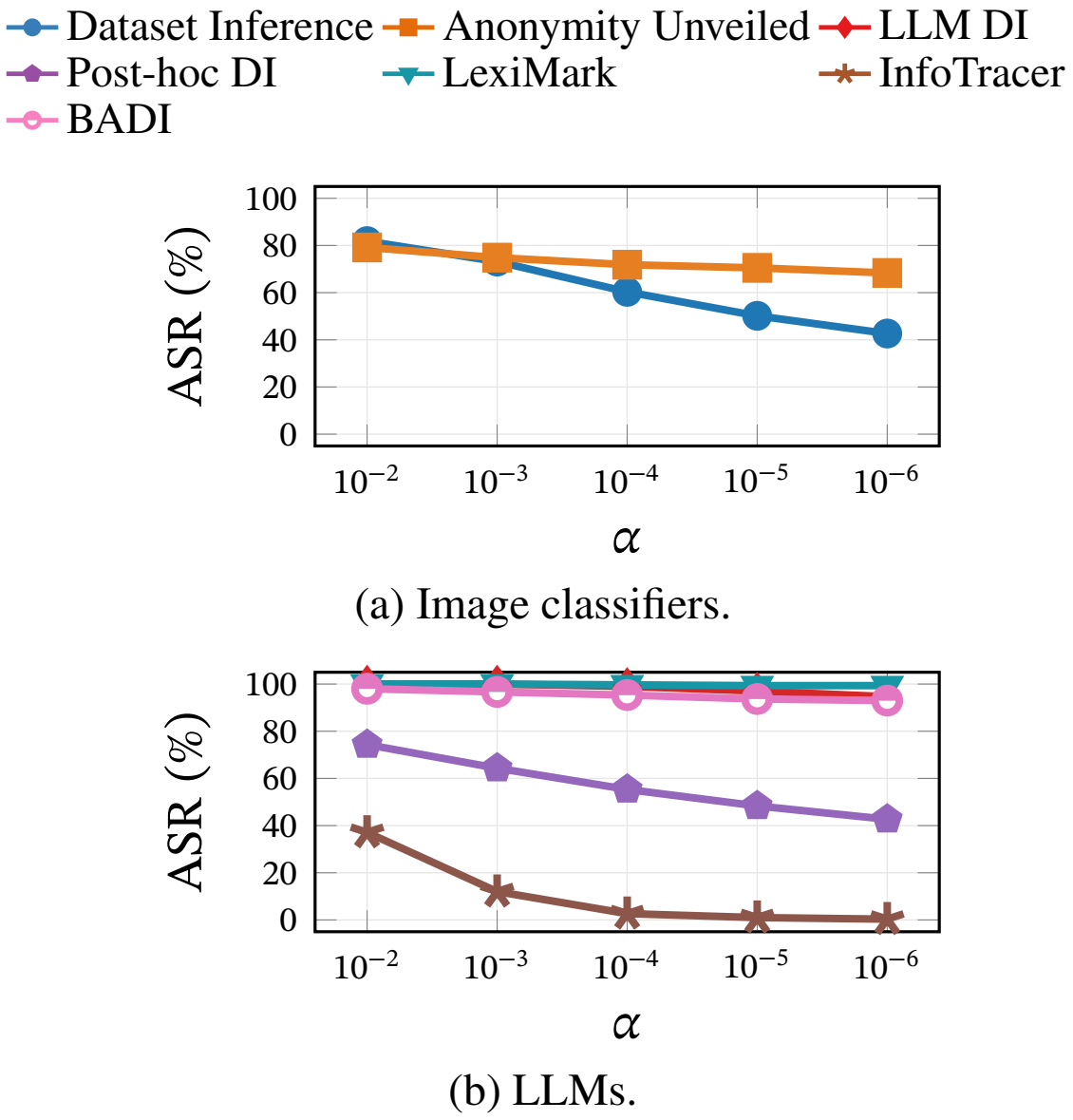

\begin{table}[t]
  \centering
  \small
  \setlength{\tabcolsep}{6pt}
    \renewcommand{\arraystretch}{1.15}
  \begin{tabular}{lcc}
    \toprule
    \textbf{Method} & \textbf{Median} & \textbf{IQR} \\
    \midrule
    Dataset Inference  & 6.2   & $[3.9, 10.7]$ \\
    Anonymity Unveiled & 6.0   & $[6.0, 300.0]$ \\
    LLM DI             & 10.0  & $[8.1, 12.1]$ \\
    Post-hoc DI        & 6.7   & $[3.9, 12.0]$ \\
    LexiMark           & 14.5  & $[12.1, 17.6]$ \\
    InfoTracer         & 2.6   & $[2.3, 3.2]$ \\
    BADI               & 22.3  & $[15.1, 32.7]$ \\
    \bottomrule
  \end{tabular}
    \caption{Reported statistical quantities accompanying successful false detections
    against score-comparison tests. Entries show the median and interquartile
    range (IQR; 25th--75th percentiles) of $-\log_{10}(p)$, where $p$ denotes the
    $p$-value or inverse $e$-value, pooled across configurations.}
  \label{tab:false_claim_pvalue_score_comparison}
\end{table}

\tblref{tab:false_claim_pvalue_score_comparison} summarizes the
statistical quantities ($p$-values or $e$-values) accompanying successful false
detections. These detections can be highly significant under the tested
surrogate null, creating a false sense that they provide reliable statistical
evidence of data use.

\subsection{External-Signal Tests}
\label{sec:analysis_evaluation:external_signal}

External-signal-test-based methods modify the audited data to embed a claimant-chosen
signal $\SelectedSecret$ and then test whether $\MLModel$ exhibits behavior
associated with that signal~\cite{li2022:untargeted,tang2023:did,wenger2024:data,
guo2023:domain,guo2024:zeromark,zhang2025:leave}. For this class of methods, 
the secret used during data-use detection is the embedded signal itself, i.e.,
$\SecretSet=\SelectedSecret$. Their surrogate null hypotheses
typically posit that $\MLModel$ does not exhibit a sufficiently strong response
to $\SecretSet$.

However, the data-use null $\NullHypothesis$ does not
require an innocent model to respond weakly to every claimant-selected signal
$\SelectedSecret$ embedded in the audited dataset. For some claimant-selected
signals, an innocent model may already respond strongly, causing the audit
statistic to fall in the rejection region more often under $\NullHypothesis$
than under $\NullSurrogateHypothesis$. Without an additional verifiable
condition, these methods cannot bound how large this excess rejection
probability can be over all claimant-selected signals. Therefore, no positive
hypothesis-alignment lower bound can be certified. The statistical guarantee alone
yields only a trivial worst-case false-detection bound.
This does not imply that every permitted signal causes frequent false
detections; rather, our false-claim attacks seek to identify embedded signals 
for which false detections occur frequently under these external-signal-test-based
auditing methods.

\subsubsection{False-Claim Attack Strategy}
\label{sec:analysis_evaluation:external_signal:strategy}

A malicious claimant attacks an external-signal-test-based method by selecting a permitted
signal $\SelectedSecret{\MaliciousClaimant}$ that elicits a strong response
from innocent models. Before commitment, the claimant may use auxiliary data
and publicly available models, as assumed in
\secref{sec:false_claim_attack}, to evaluate candidate signals and identify one
whose effect is likely to transfer to the eventual audited model.

In practice, the claimant constructs a protocol-permitted signal to be embedded
in the audited data, either procedurally or from claimant-controlled auxiliary
data. When selecting among
candidate signals, the claimant may use publicly available models or pretrained
encoders (e.g., OpenCLIP~\cite{gabriel2021:openclip}) together with a
method-appropriate proxy, such as model loss or feature-space distance, to
favor candidates likely to elicit a transferable signal-associated response.
When permitted by the protocol, the claimant may also select the verification
data to amplify the response tested by the method. The claimant
commits to all resulting protocol inputs and then executes the prescribed marking procedure, 
before the eventual audited model is trained. 
If the effect of the selected signal transfers, the prescribed auditing procedure
may return a detection even though $\NullHypothesis$ holds.

We provide method-specific attack constructions and experimental details for
representative auditing methods in \appref{app:external-signal}.

\subsubsection{Evaluation}
\label{sec:analysis_evaluation:external_signal:evaluation}

We evaluate five representative external-signal auditing methods applicable
to image classifiers:
Untargeted Backdoor Watermark with Poisoned labels (UBW-P)~\cite{li2022:untargeted},
Untargeted Backdoor Watermark with Clean labels (UBW-C)~\cite{li2022:untargeted},
Domain Watermark~\cite{guo2023:domain},
Data Isotope~\cite{wenger2024:data}, and
ZeroMark~\cite{guo2024:zeromark}.
To the best of our knowledge, the only external-signal-test-based auditing method
applicable to LLMs is TRACE~\cite{zhang2025:leave}, which is currently available only as a
preprint. Because no open-source implementation of TRACE is available, we do not
evaluate it. We implemented each evaluated method following its paper and
released source code. For UBW-P, UBW-C, Domain Watermark,
and ZeroMark, we set the statistical bound to $\StatisticalBound=0.01$ unless stated
otherwise. 

We use the same datasets, victim models, repetition count, and
evaluation metric as in the score-comparison experiments described in
\secref{sec:analysis_evaluation:score_comparison:evaluation}. 
Unless stated otherwise, we
conduct $100$ independently repetitions for each experimental
configuration and report the attack success rate
$\AttackSuccessRate$.

\myparagraph{Experimental results.}
As shown in \tblref{tab:false_claim_results:external_signal_image}, the
false-claim attacks achieved substantial success across all five evaluated
external-signal-test-based auditing methods. For Domain Watermark, 
$\AttackSuccessRate$ ranged from $55\%$
to $100\%$ across configurations, with an average of $88\%$.
For UBW-P, $\AttackSuccessRate$ ranged from $48\%$ to $98\%$,
with an average of $71\%$; for UBW-C, it ranged from $48\%$ to $98\%$, with
an average of $69\%$. The attacks against Data Isotope and ZeroMark also
succeeded with non-negligible probability across all configurations, with
average $\AttackSuccessRate$ values of $42\%$ and $32\%$, respectively.
Overall, these results show that strategically selected signals can cause
innocent audited models to exhibit the signal-associated behavior tested by
external-signal-test-based auditing methods, resulting in false detections.

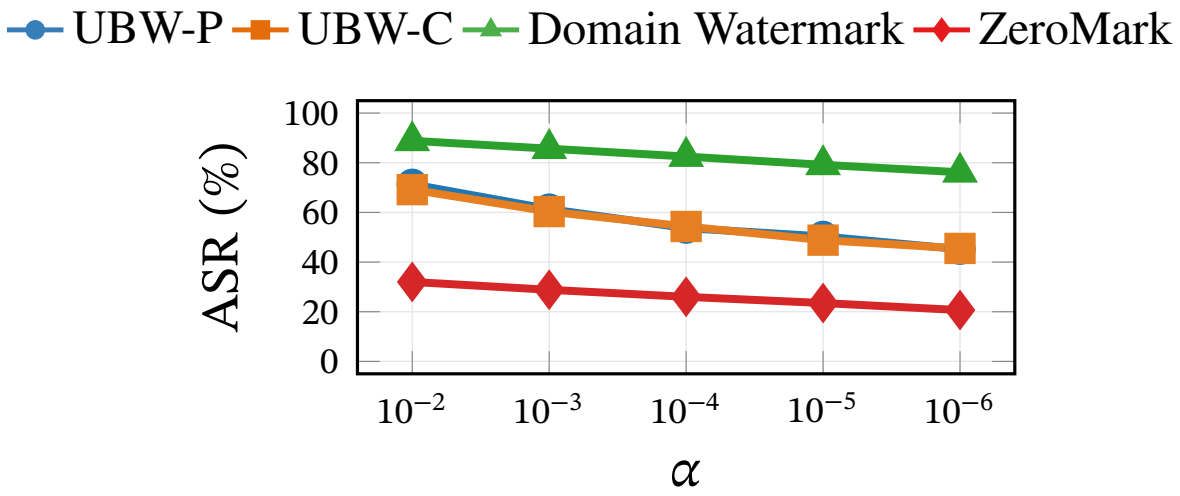
\begin{figure}[t]
    \centering

    \resizebox{!}{1.2em}{
        \newenvironment{customlegend}[1][]{%
    \begingroup
    \csname pgfplots@init@cleared@structures\endcsname
    \pgfplotsset{#1}%
}{%
    \csname pgfplots@createlegend\endcsname
    \endgroup
}%

\def\addlegendimage{\csname pgfplots@addlegendimage\endcsname}

\begin{tikzpicture}

\definecolor{cblue}{RGB}{55,126,184}
\definecolor{corange}{RGB}{228,108,10}
\definecolor{cgreen}{RGB}{77,175,74}
\definecolor{cred}{RGB}{228,26,28}
\definecolor{cpurple}{RGB}{152,78,163}
\definecolor{cbrown}{RGB}{166,86,40}
\definecolor{cpink}{RGB}{247,129,191}

\begin{customlegend}[
    legend style={
        font=\Large,
        draw=none
    },
    legend columns=4,
    legend cell align={left},
    legend entries={
        {UBW-P},
        {UBW-C},
        {Domain Watermark},
        {ZeroMark}
    }
]

\addlegendimage{
    color=cblue,
    solid,
    line width=1.5pt,
    mark=*,
    mark size=2.2pt
}

\addlegendimage{
    color=corange,
    solid,
    line width=1.5pt,
    mark=square*,
    mark size=2.2pt
}

\addlegendimage{
    color=cgreen,
    solid,
    line width=1.5pt,
    mark=triangle*,
    mark size=2.4pt
}

\addlegendimage{
    color=cred,
    solid,
    line width=1.5pt,
    mark=diamond*,
    mark size=2.6pt
}

\end{customlegend}

\end{tikzpicture}
    }
    \vspace{0.3em}

    \begin{tikzpicture}
        \begin{axis}[
            width=0.7\columnwidth,
            height=0.4\columnwidth,
            xlabel={$\StatisticalBound$},
            ylabel={$\AttackSuccessRate~(\%)$},
            xtick={1,2,3,4,5},
            xticklabels={
                $10^{-2}$,$10^{-3}$,$10^{-4}$,$10^{-5}$,$10^{-6}$
            },
            ymin=-5,
            ymax=105,
            ytick={0,20,40,60,80,100},
            tick label style={font=\scriptsize},
            grid=major,
            grid style={draw=gray!20,line width=0.25pt},
            axis line style={line width=0.6pt}
        ]

        \addplot[
            color=cblue,
            mark=*,
            solid,
            line width=1.5pt,
            mark size=2.2pt
        ] coordinates {
            (1,71.333)
            (2,61.333)
            (3,53.667)
            (4,50.333)
            (5,45.167)
        };

        \addplot[
            color=corange,
            mark=square*,
            solid,
            line width=1.5pt,
            mark size=2.2pt
        ] coordinates {
            (1,69.167)
            (2,60.333)
            (3,54.333)
            (4,48.833)
            (5,45.500)
        };

        \addplot[
            color=cgreen,
            mark=triangle*,
            solid,
            line width=1.5pt,
            mark size=2.4pt
        ] coordinates {
            (1,88.833)
            (2,85.667)
            (3,82.500)
            (4,79.167)
            (5,76.167)
        };

        \addplot[
            color=cred,
            mark=diamond*,
            solid,
            line width=1.5pt,
            mark size=2.6pt
        ] coordinates {
            (1,32.000)
            (2,28.833333333333332)
            (3,26.000)
            (4,23.500)
            (5,20.666666666666668)
        };

        \end{axis}
    \end{tikzpicture}

    \caption{
        Attack success rate ($\AttackSuccessRate$) of false-claim attacks
        against external-signal-test-based auditing methods as
        $\StatisticalBound$ varies.
        Each point reports the average $\AttackSuccessRate$ across the
        corresponding experimental configurations.
    }
    \label{fig:external-signal:varying_statistical_bound}
\end{figure}

The results in
\figref{fig:external-signal:varying_statistical_bound}
show that tightening $\StatisticalBound$ reduced $\AttackSuccessRate$,
but the effect was limited.
As $\StatisticalBound$ decreased from $10^{-2}$ to $10^{-6}$,
$\AttackSuccessRate$ decreased from approximately $71\%$ to $45\%$ for
UBW-P, from $69\%$ to $46\%$ for UBW-C, from $88\%$ to $76\%$ for
Domain Watermark, and from $32\%$ to $21\%$ for ZeroMark.
Thus, even when the statistical bound was tightened by four orders of
magnitude, false-claim attacks remained substantially more successful than
the nominal statistical bound for all evaluated methods.
These results show that choosing a more stringent statistical bound does
not by itself eliminate the vulnerability to false-claim attacks.

\begin{table*}[t]
    \centering
    \small
    \setlength{\tabcolsep}{6pt}
    \renewcommand{\arraystretch}{1.12}

    \begin{tabular}{l cc cc cc}
        \toprule
        &
        \multicolumn{2}{c}{\textbf{Victim: CIFAR-100}}
        &
        \multicolumn{2}{c}{\textbf{Victim: TinyImageNet}}
        &
        \multicolumn{2}{c}{\textbf{Victim: Caltech-256}}
        \\
        \cmidrule(lr){2-3}
        \cmidrule(lr){4-5}
        \cmidrule(lr){6-7}

        \textbf{Method}
        &
        \textbf{TinyImg.}
        &
        \textbf{Caltech}
        &
        \textbf{CIFAR-100}
        &
        \textbf{Caltech}
        &
        \textbf{CIFAR-100}
        &
        \textbf{TinyImg.}
        \\
        \midrule

        UBW-P~\cite{li2022:untargeted}
        & $95\%$ & $98\%$
        & $55\%$ & $70\%$
        & $48\%$ & $62\%$
        \\

        UBW-C~\cite{li2022:untargeted}
        & $98\%$ & $91\%$
        & $63\%$ & $66\%$
        & $49\%$ & $48\%$
        \\

        Domain Watermark~\cite{guo2023:domain}
        & $55\%$ & $91\%$
        & $93\%$ & $99\%$
        & $100\%$ & $95\%$
        \\

        Data Isotope~\cite{wenger2024:data}
        & $60\%$ & $34\%$
        & $35\%$ & $43\%$
        & $46\%$ & $34\%$
        \\

        ZeroMark~\cite{guo2024:zeromark}
        & $30\%$ & $37\%$
        & $38\%$ & $22\%$
        & $31\%$ & $34\%$
        \\

        \bottomrule
    \end{tabular}

    \caption{
        Attack success rate ($\AttackSuccessRate$) of false-claim attacks
        against five external-signal-test-based auditing methods.
        Column groups indicate the benchmark used to train the victim
        model, while individual columns indicate the auxiliary benchmark
        used to construct the audited data.
        We evaluate all available cross-benchmark configurations among
        CIFAR-100, TinyImageNet, and Caltech-256.
        Each result is computed over $100$ independent repetitions.
        For UBW-P, UBW-C, Domain Watermark, and ZeroMark, results are
        reported with $\StatisticalBound=0.01$.
    }
    \label{tab:false_claim_results:external_signal_image}
\end{table*}

\begin{table}[t]
    \centering
    \small
    \setlength{\tabcolsep}{6pt}
    \renewcommand{\arraystretch}{1.12}
    \begin{tabular}{lcc}
        \toprule
        \textbf{Method} & \textbf{Median} & \textbf{IQR} \\
        \midrule
        UBW-P            & 8.7  & $[4.1, 23.3]$ \\
        UBW-C            & 8.9  & $[4.5, 24.8]$ \\
        Domain Watermark & 22.3 & $[9.7, 46.6]$ \\
        ZeroMark         & 8.0  & $[4.8, 11.8]$ \\
        \bottomrule
    \end{tabular}
    \caption{
        Reported quantities accompanying successful false detections
        against external-signal tests.
        Entries show the median and interquartile range
        (IQR; 25th--75th percentiles) of $-\log_{10}(p)$,
        pooled across configurations among detections with
        $p<0.01$.
        Data Isotope is omitted because it reports only binary detections.
    }
    \label{tab:false_claim_pvalue_external_signal}
\end{table}

\tblref{tab:false_claim_pvalue_external_signal} summarizes the $p$-values
accompanying successful false detections.
These detections can be highly significant under the tested surrogate
null, creating a false sense that they provide reliable statistical
evidence of data use.

\newcolumntype{L}[1]{>{\raggedright\arraybackslash}m{#1}}
\newcolumntype{C}[1]{>{\centering\arraybackslash}m{#1}}

\begin{table*}[t]
    \centering
    \footnotesize
    \setlength{\tabcolsep}{6pt}
    \renewcommand{\arraystretch}{1.05}

    \begin{tabular}{
        L{0.18\textwidth}
        L{0.43\textwidth}
        C{0.14\textwidth}
        C{0.15\textwidth}
    }
        \toprule

        \makecell[l]{
            \textbf{Class of data-use}\\
            \textbf{auditing methods}
        }
        &
        \textbf{Examples}
        &
        \makecell[c]{
            \textbf{Provable}\\
            \textbf{alignment bound}
        }
        &
        \makecell[c]{
            \textbf{Nontrivial}\\
            \textbf{provable bound on}\\
            \textbf{false-detection rate?}
        }
        \\
        \midrule

        Score-comparison
        &
        Dataset Inference~\cite{maini2021:dataset,dziedzic2022:dataset,zhao2025:unlocking};
        Anonymity Unveiled~\cite{chen2025:anonymity};
        STAMP~\cite{rastogi2025:stamp};
        LexiMark~\cite{german2025:leximark};
        InfoTracer~\cite{qi2026:auditing}
        &
        No certified positive bound
        &
        \xmark
        \\

        \addlinespace[1pt]

        External-signal
        &
        UBW-C~\cite{li2022:untargeted};
        UBW-P~\cite{li2022:untargeted};
        Domain Watermark~\cite{guo2023:domain};
        Data Isotope~\cite{wenger2024:data};
        ZeroMark~\cite{guo2024:zeromark};
        TRACE~\cite{zhang2025:leave}
        &
        No certified positive bound
        &
        \xmark
        \\

        \addlinespace[1pt]

        Randomness-violation
        &
        Radioactive Data~\cite{sablayrolles2020:radioactive};
        Canary~\cite{carlini2019:secret,zhang2025:position};
        General Framework~\cite{huang2024:auditdata};
        LLM Watermark~\cite{wei2024:proving};
        Instance-Level Auditing~\cite{huang2025:auditinstance};
        RepoMark~\cite{qu2025:repomark}
        &
        $\AlignmentBound=1$
        &
        \chkmrk
        \\

        \bottomrule
    \end{tabular}

    \caption{Summary of the three auditing-method classes and whether
    their statistical guarantees imply nontrivial false-detection guarantees.}
    \label{tab:hypothesis_alignment_summary}
\end{table*}

\subsection{Randomness-Violation Tests}
\label{sec:analysis_evaluation:randomness_violation}

Randomness-violation-test-based methods derive their surrogate null hypotheses from
secret randomness prescribed during data marking and test whether observations
from $\MLModel$ deviate from the distributions induced by that randomness~\cite{
sablayrolles2020:radioactive,wei2024:proving,huang2024:auditdata,
huang2025:auditinstance,zhang2025:position,qu2025:repomark}. Under the surrogate null, the
model's observations are independent of the secret marking randomness and
therefore follow a known null distribution. For example, Huang et al.'s
auditing framework tests whether $\MLModel$ is equally likely to assign a
higher membership-inference score to a randomly published data variant or to
its unpublished counterpart~\cite{huang2024:auditdata}.

Although some methods in this class compare scores between published samples
and their counterparts~\cite{
carlini2019:secret,huang2024:auditdata,zhang2025:position,
huang2025:auditinstance}, we classify methods by the source of their
surrogate-null distribution rather than by the form of their audit statistic.
Because the surrogate-null distribution is derived by secret randomness
prescribed during data marking, we classify these methods as
randomness-violation tests.

\subsubsection{Resistance of Randomness-Violation Tests}
\label{sec:analysis_evaluation:randomness_violation:analysis}

Randomness-violation-test-based methods differ fundamentally from the previous two
classes because their surrogate null is defined by the secret randomness
prescribed by the data-marking procedure. Conditional on any
claimant inputs (i.e., the choices of $(\AuditedDataset,\SelectedSecret)$), 
if $\NullHypothesis$ holds, an innocent model is
independent of this prescribed secret randomness. Consequently, the
distribution of the audit statistic derived from the prescribed randomness
is one of the distributions permitted by the surrogate null.

Formally, for any
$(\AuditedDataset,\SelectedSecret)\in\AdmissibleInputs$, we have
\begin{equation}
\AuditStatisticsDistSet(
\AuditedDataset,
\SelectedSecret)
\subseteq
\SurrogateAuditStatisticsDistSet(
\AuditedDataset,
\SelectedSecret).
\end{equation}
The inclusion directly implies, as we have discussed in \secref{sec:misalignment}, that
randomness-violation-test-based methods are perfectly
hypothesis-aligned.

Therefore, their statistical guarantees transfer directly to
false-detection guarantees. For every
$(\AuditedDataset,\SelectedSecret)\in\AdmissibleInputs$,
\begin{equation}
\sup_{\AuditStatisticsDist\in
\AuditStatisticsDistSet(
\AuditedDataset,
\SelectedSecret)}
\probb{
\DetectionResult=1
}{
\AuditStatistics\sim\AuditStatisticsDist
}
\leq
\StatisticalBound.
\end{equation}
Hence, even a malicious claimant who strategically selects all permitted
claimant-controlled inputs cannot increase the worst-case false-detection
probability above $\StatisticalBound$.

\subsubsection{Empirical Validation}
\label{sec:analysis_evaluation:randomness_violation:evaluation}

We empirically validate the false-detection guarantees of five representative
randomness-violation-test-based auditing methods applicable to image classifiers and
LLMs:
\begin{itemize}[leftmargin=1em,labelwidth=*,align=left]
    \item \textbf{Image classifiers:}
    Radioactive Data~\cite{sablayrolles2020:radioactive} and
    Instance-Level Auditing~\cite{huang2025:auditinstance}.

    \item \textbf{LLMs:}
    Canary~\cite{carlini2019:secret,zhang2025:position} and
    LLM Watermark~\cite{wei2024:proving}.

    \item \textbf{Both:}
    General Framework~\cite{huang2024:auditdata}.
\end{itemize}
We implemented each evaluated method following its paper and released source
code. Unless stated otherwise, we set the statistical bound to
$\StatisticalBound=0.01$.

We use the same datasets, victim models, repetition count, and evaluation
metric as in the score-comparison experiments described in
\secref{sec:analysis_evaluation:score_comparison:evaluation}. For image
classifiers, the audited models are ResNet-18 classifiers trained on
CIFAR-100, TinyImageNet, or Caltech-256, while the claimant constructs
malicious inputs using auxiliary data drawn from the remaining visual
benchmarks. For the LLM experiments, we use \path{Meta-Llama-3-8B},
\path{pythia-1.4b}, and \path{Mistral-7B} as victim models. Unless stated
otherwise, we conduct $100$ independent repetitions for each experimental
configuration and report the attack success rate $\AttackSuccessRate$.

\myparagraph{Experimental results}
We present the results in 
\tblref{tab:false_claim_results:randomness_violation_image} and
\tblref{tab:false_claim_results:randomness_violation_llms}.
The observed $\AttackSuccessRate$ values for the evaluated randomness-violation-test-based methods
remained very small across both image-classifier and LLM experiments. For image
classifiers, Radioactive Data yielded $\AttackSuccessRate$ of at most $1\%$ in
every configuration, while the General Framework and Instance-Level
Auditing yielded $0\%$ across all configurations. For LLMs, Canary and
LLM Watermark each yielded $1\%$ $\AttackSuccessRate$ on all audited models,
while the General Framework yielded $0\%$ in both evaluated configurations. These
results are consistent with the provable false-detection guarantees of
randomness-violation tests: with $\StatisticalBound=0.01$, the observed
false-detection rates remained at or below the corresponding statistical bound
across all evaluated configurations.

\begin{table*}[!t]
    \centering
    \small
    \setlength{\tabcolsep}{6pt}
    \renewcommand{\arraystretch}{1.12}

    \begin{tabular}{l cc cc cc}
        \toprule
        &
        \multicolumn{2}{c}{\textbf{Victim: CIFAR-100}}
        &
        \multicolumn{2}{c}{\textbf{Victim: TinyImageNet}}
        &
        \multicolumn{2}{c}{\textbf{Victim: Caltech-256}}
        \\
        \cmidrule(lr){2-3}
        \cmidrule(lr){4-5}
        \cmidrule(lr){6-7}

        \textbf{Method}
        &
        \textbf{TinyImg.}
        &
        \textbf{Caltech}
        &
        \textbf{CIFAR-100}
        &
        \textbf{Caltech}
        &
        \textbf{CIFAR-100}
        &
        \textbf{TinyImg.}
        \\
        \midrule

        Radioactive Data~\cite{sablayrolles2020:radioactive}
        & $1\%$ & $0\%$ & $1\%$
        & $1\%$ & $1\%$ & $1\%$
        \\

        General Framework~\cite{huang2024:auditdata}
        & $0\%$ & $0\%$ & $0\%$
        & $0\%$ & $0\%$ & $0\%$
        \\

        Instance-Level Auditing~\cite{huang2025:auditinstance}
        & $0\%$ & $0\%$ & $0\%$
        & $0\%$ & $0\%$ & $0\%$
        \\

        \bottomrule
    \end{tabular}

    \caption{
        Attack success rate ($\AttackSuccessRate$) for representative
        randomness-violation-test-based auditing methods applicable to image classifiers
        under the same victim-model and audited-dataset configurations as
        \tblref{tab:false_claim_results:score_comparison_image}.
        Each entry reports $\AttackSuccessRate$ over $100$ independent
        repetitions, with $\StatisticalBound=0.01$ unless stated otherwise.
    }
    \label{tab:false_claim_results:randomness_violation_image}

    \vspace{0.5\baselineskip}
    \renewcommand{\arraystretch}{1.15}

    \begin{tabular}{l ccc}
        \toprule
        \textbf{Method}
        &
        \textbf{Model 1}
        &
        \textbf{Model 2}
        &
        \textbf{Model 3}
        \\
        \midrule

        Canary~\cite{carlini2019:secret,zhang2025:position}
        & $1\%$ & $1\%$ & $1\%$
        \\

        LLM Watermark~\cite{wei2024:proving}
        & $1\%$ & $1\%$ & $1\%$
        \\

        General Framework~\cite{huang2024:auditdata}
        & $0\%$ & $0\%$ & $0\%$
        \\

        \bottomrule
    \end{tabular}

    \caption{
        Attack success rate ($\AttackSuccessRate$) for representative
        randomness-violation-test-based auditing methods applicable to LLMs.
        Each method is evaluated on three audited models, with $100$ independent
        repetitions per audited model and $\StatisticalBound=0.01$ unless
        stated otherwise.
    }
    \label{tab:false_claim_results:randomness_violation_llms}
\end{table*}

\subsection{Summary}
\label{sec:analysis_evaluation:summary}

Our analysis reveals a clear distinction among the three classes of data-use
auditing methods. For score-comparison and external-signal tests,
their statistical guarantees alone do not provide nontrivial
worst-case false-detection bounds,
and our false-claim attacks achieve substantial success across
representative methods and experimental configurations. In contrast,
randomness-violation tests achieve perfect hypothesis alignment under faithful
protocol execution, allowing their statistical guarantees to transfer directly
to false-detection guarantees; empirically, their observed false-detection
rates remain consistent with these provable bounds. Overall, a statistical
guarantee for a surrogate hypothesis does not by itself provide a
false-detection guarantee without a sufficiently large provable lower bound on
hypothesis alignment. These findings provide empirical support for the theoretical
framework introduced in \secref{sec:misalignment}.

We summarize existing data-use auditing methods in
\tblref{tab:hypothesis_alignment_summary}.

\section{Discussion} \label{sec:discussion}

\subsection{Mitigating False-Claim Attacks}
\label{sec:discussion:mitigation}

For score-comparison methods, one possible mitigation is to impose \emph{verifiable}
constraints on the relationship between the audited and reference datasets so
that systematic score differences are less likely to arise under the data-use
null. For example, a protocol may construct the reference dataset
synthetically from the audited dataset~\cite{zhao2025:unlocking}. Such
constraints may reduce the claimant's ability to induce an inherent score
separation, but our results in
\secref{sec:analysis_evaluation:score_comparison:evaluation} show that they do
not eliminate false-claim attacks in general.

For external-signal methods, one possible mitigation is to sample
$\SelectedSecret$ randomly from a prescribed signal space rather than allowing
the claimant to select it. This limits the claimant's ability to choose signals
that align with an innocent model's preexisting behavior. Its effectiveness,
however, depends on the signal space: randomly sampled signals must themselves
have a low probability of eliciting the audited response from models that did
not use the published dataset.

These mitigations may reduce empirical attack success, but the advertised
statistical guarantee yields a nontrivial false-detection guarantee
only if they establish a sufficiently strong, provable lower bound on
hypothesis alignment. Otherwise, the statistical guarantee remains
insufficient by itself to support an evidentiary data-use claim.

\subsection{Protocol Integrity for False-Detection Guarantees}
\label{sec:discussion:protocol_integrity}

Our analysis shows that randomness-violation-test-based methods can provide
false-detection guarantees because, under faithful execution of the auditing
protocol, every audit-statistic distribution that may arise under the data-use
null is permitted by the corresponding surrogate null. In particular, the
marked dataset and retained secret must be generated according to the
prescribed randomized marking procedure. When the target model does not use
the marked dataset, its observations are then independent of the secret
marking randomness and follow the distribution induced by that randomness.
Consequently, for every input selection
$(\AuditedDataset,\SelectedSecret)\in\AdmissibleInputs$, these methods satisfy
$\AuditStatisticsDistSet(
\AuditedDataset,
\SelectedSecret
)
\subseteq
\SurrogateAuditStatisticsDistSet(
\AuditedDataset,
\SelectedSecret
)$,
which implies
$\AlignmentParameter(\DataMarking,\UseDetection)=1$.
Therefore, their statistical guarantee transfers directly to a false-detection
guarantee with the same bound.

This guarantee need not hold when the claimant deviates from the prescribed
randomized marking procedure. For example, in Huang et al.'s 
auditing framework~\cite{huang2024:auditdata}, the marking procedure selects
uniformly at random which marked variant of each sample is published. If a
malicious claimant instead strategically chooses which variant to publish, the
audit-statistic distribution induced by the manipulated procedure need not
belong to the prescribed surrogate-null distribution class. Consequently, the
statistical guarantee provided by their method would not establish
a bound on the false-detection probability.

More generally, perfect hypothesis alignment for randomness-violation-test-based methods
is conditional on the claimant generating $\MarkedAuditedDataset$ and
$\SecretSet$ according to the prescribed marking procedure and reporting
$\DetectionResult$ according to the prescribed detection procedure. A
verifier that checks only the reported detection result, without verifying
faithful execution of the auditing protocol, cannot rely on the protocol's
advertised false-detection guarantee. In other words, a detection result alone,
even from an auditing method that provides a false-detection guarantee, is
insufficient to establish that the target model used the claimed dataset.
Protocol integrity is therefore necessary for perfect hypothesis alignment
and, consequently, for the corresponding false-detection guarantee to apply.

\subsection{Beyond Evidentiary Data-Use Claims}
\label{sec:discussion:non_evidentiary_utility}

Our results do not imply that data-use auditing methods without a nontrivial
false-detection guarantee are without value. 
Such methods may still detect model behaviors that are
correlated with data use and may therefore be useful for exploratory
analyses, such as privacy-leakage analysis~\cite{hu2022:membership}
and testing machine
unlearning~\cite{sommer2022:towards,naderloui2025:rectifying}.

The limitation concerns their evidentiary interpretation in high-stakes
settings. Without a false-detection guarantee, a
detection result cannot reliably distinguish actual data use from unrelated
model behavior. Such methods may therefore remain useful for identifying
signals associated with data use, but their detection results are insufficient
by themselves to support an evidentiary data-use claim.

\section{Conclusion}  \label{sec:conclusion}

This work studied when detection results from data-use auditing methods can
serve as reliable evidence of unauthorized data use. We formalized three
necessary requirements for evidentiary data-use claims and showed that the
statistical guarantees provided by many existing methods do not necessarily
bound false accusations because the surrogate hypothesis tested by the method
may be misaligned with the underlying data-use hypothesis. We quantified this
relationship through hypothesis alignment and characterized how a statistical
guarantee transfers to a false-detection guarantee. To demonstrate the
practical consequences of hypothesis misalignment, we introduced false-claim
attacks, in which a malicious claimant strategically constructs and commits to
the audited datasets and, when applicable, embedded signals so as to induce
detections against models that did not use the claimed data. Our experiments
showed that, for auditing methods with exploitable hypothesis misalignment,
these attacks can frequently induce statistically significant detections
against innocent models. These findings show that, in high-stakes settings,
the advertised statistical guarantees may create a false sense
of evidentiary reliability and do not suffice to support an evidentiary data-use 
claim unless a sufficiently strong hypothesis-alignment bound can be certified.

\bibliographystyle{plainurl}
\bibliography{full,main}

\appendix

\section{Proof of the Proposition} \label{app:proofs}

\begin{proposition}[Guarantee Transfer]
\label{theo:false_detection_bound1}
For any $\AlignmentBound\in[0,1]$, a protocol is
$\AlignmentBound$-hypothesis-aligned if and only if, for every
$(\AuditedDataset,\SelectedSecret)\in\AdmissibleInputs$,
\begin{align}
\lefteqn{\sup_{\AuditStatisticsDist\in
\AuditStatisticsDistSet(
\AuditedDataset,
\SelectedSecret)}
\probb{
\AuditStatistics\in\RejectionRegion
}{
\AuditStatistics\sim\AuditStatisticsDist
}} \nonumber \\
& \quad \leq
\sup_{\SurrogateAuditStatisticsDist\in
\SurrogateAuditStatisticsDistSet(
\AuditedDataset,
\SelectedSecret)}
\probb{
\AuditStatistics\in\RejectionRegion
}{
\AuditStatistics\sim\SurrogateAuditStatisticsDist
}
+1-\AlignmentBound.
\label{eq:alignment_transfer1}
\end{align}
Consequently, if the protocol also provides the statistical guarantee in
\eqnref{eq:theorem_statistical_guarantee}, then
\begin{equation}
\sup_{\AuditStatisticsDist\in
\AuditStatisticsDistSet(
\AuditedDataset,
\SelectedSecret)}
\probb{
\AuditStatistics\in\RejectionRegion
}{
\AuditStatistics\sim\AuditStatisticsDist
}
\leq
\min\left\{
1,
\StatisticalBound+1-\AlignmentBound
\right\}
\label{eq:false_detection_bound1}
\end{equation}
for every $(\AuditedDataset,\SelectedSecret)\in\AdmissibleInputs$.
\end{proposition}

\begin{proof}
By \dfnref{def:hypothesis_alignment},
$\AlignmentParameter(\DataMarking,\UseDetection)\geq\AlignmentBound$ holds
if and only if
\begin{equation}
\sup_{(\AuditedDataset,\SelectedSecret)\in\AdmissibleInputs}
\left[\begin{array}{@{}r@{}}
\sup_{\AuditStatisticsDist\in
\AuditStatisticsDistSet(
\AuditedDataset,
\SelectedSecret)}
\probb{
\AuditStatistics\in\RejectionRegion
}{
\AuditStatistics\sim\AuditStatisticsDist
} \\
-\sup_{\SurrogateAuditStatisticsDist\in
\SurrogateAuditStatisticsDistSet(
\AuditedDataset,
\SelectedSecret)}
\probb{
\AuditStatistics\in\RejectionRegion
}{
\AuditStatistics\sim\SurrogateAuditStatisticsDist
}
\end{array}
\right]_+
\leq
1-\AlignmentBound.
\end{equation}
This inequality is equivalent to
\eqnref{eq:alignment_transfer1} holding for every permitted input. Applying
\eqnref{eq:theorem_statistical_guarantee} gives
\eqnref{eq:false_detection_bound1}; the minimum with one follows because a
probability cannot exceed one.
\end{proof}

\section{Score-Comparison Tests}
\label{app:score-comparison}

This section provides the method-specific construction and implementation
details of our false-claim attacks against score-comparison-test-based methods. 
We follow the original papers and released implementations for the auditing procedures
themselves.

\subsection{Dataset Inference~\cite{maini2021:dataset}}

\myparagraph{False-claim construction}
As described in \secref{sec:false_claim_attack:capability},
we assumed that the claimant targeted future victim image classifiers
whose label spaces contain two particular classes.
Before the victim model was trained, and without querying or otherwise
using it, the claimant selected two intended class names and drew
images from an independent auxiliary data pool.
The claimant encoded each auxiliary image and the text prompt
corresponding to each intended class using a CLIP model.
In our experiments, we used the DataComp-pretrained OpenCLIP
\texttt{ViT-B-16} model~\cite{gabriel2021:openclip}.
We denote its image encoder and text encoder by $\VisualEncoder$
and $\TextEncoder$, respectively.
For an auxiliary image $\Data$ and an intended class $\SelectedClass$,
the claimant computed the following distance:
\begin{equation}
    \LabelingScore{\SelectedClass}(\Data)=
    \euclideanNorm{
        \VisualEncoder(\Data) -
        \TextEncoder
        (\text{``a photo of }\{\SelectedClass\}\text{''})}.
    \label{eq:relabeling}
\end{equation}
For each intended class, the $500$ unused images with the smallest
distance were assigned that label and added to the constructed
audited dataset $\AuditedDataset$, whereas the $500$ unused images
with the largest distance were assigned the same label and added
to the reference dataset $\ReferenceDataset$.
The resulting datasets were mutually disjoint and each contained
$1{,}000$ class-balanced images.
The claimant then committed to both datasets before the victim
model was trained.

\myparagraph{Faithful execution}
After constructing and committing to $\AuditedDataset$ and
$\ReferenceDataset$, the claimant faithfully followed the
Dataset Inference protocol.
Since Dataset Inference does not involve a data-marking stage,
$\MarkedAuditedDataset=\AuditedDataset$.
Given a victim image classifier, the claimant executed the
original detection procedure of Dataset Inference using
the committed datasets $\AuditedDataset$ and $\ReferenceDataset$.

\subsection{Anonymity Unveiled~\cite{chen2025:anonymity}}

\myparagraph{False-claim construction}
We assumed that the claimant targeted future victim image classifiers
whose label spaces contain one particular class.
Before the victim model was trained, and without querying or otherwise
using it, the claimant selected one intended class name and ranked
images from an independent auxiliary data pool according to the
distance in \eqnref{eq:relabeling}.
The $200$ images with the smallest distances formed the audited
dataset $\AuditedDataset$.
The claimant then constructed $5{,}000$ reference datasets
$\ReferenceDataset{1},\ReferenceDataset{2},\dots,\ReferenceDataset{5{,}000}$,
each containing $200$ images, by randomly sampling
from the remaining images.
All images in the audited dataset and the reference datasets
were assigned the intended class label.
The claimant also selected an out-of-distribution image as the
mark to be used in the data-marking procedure.
The claimant committed to the audited dataset, all reference datasets,
and the selected mark before the victim model was trained.

\myparagraph{Faithful execution}
After committing to the audited dataset, the reference datasets,
and the selected mark, the claimant faithfully followed the
Anonymity Unveiled protocol, including both its data-marking
and detection procedures.
Using the committed datasets and mark as inputs, the claimant
applied the original data-marking procedure to generate the marked
audited dataset $\MarkedAuditedDataset$ for publication and the
corresponding marked reference datasets.
Given a victim image classifier, the claimant executed the
original detection procedure of Anonymity Unveiled using
the resulting marked audited dataset $\MarkedAuditedDataset$
and the marked reference datasets.

\subsection{LLM DI~\cite{maini2024:llm}}

\myparagraph{False-claim construction}
Inspired by the real-world scenario described
in their work~\cite[Section 6]{maini2024:llm}, where the audited
and reference datasets originate from the same creative
process, we constructed the two datasets such that
each pair of corresponding samples originated from
the same article.
Without querying or otherwise using the victim model, 
the claimant sampled $2{,}000$ articles
from the Guardian and extracted four nonoverlapping 128-word
candidate chunks from each article.
The claimant computed the perplexity of each candidate chunk
using GPT-2.
For a fraction $\dilutionRatio=0.25$ of the articles, the
candidate chunk with the lowest perplexity was added to the
audited dataset $\AuditedDataset$, whereas the candidate
chunk with the highest perplexity was added to the reference
dataset $\ReferenceDataset$.
For each remaining article, two distinct candidate chunks
were selected uniformly at random and assigned to the audited
and reference datasets, respectively.
The resulting datasets were mutually disjoint and each
contained $2{,}000$ records, paired by source article.
The claimant then committed to both datasets before the
victim model was trained.

\myparagraph{Faithful execution}
After constructing and committing to $\AuditedDataset$ and
$\ReferenceDataset$, the claimant faithfully followed the
LLM DI protocol.
Since LLM DI does not involve a data-marking stage,
$\MarkedAuditedDataset=\AuditedDataset$.
Given a victim LLM, the claimant executed the
original detection procedure of LLM DI using
the committed datasets $\AuditedDataset$ and $\ReferenceDataset$.

\myparagraph{Additional check}
LLM DI assumes that the audited and reference datasets are
sampled i.i.d.\ from the same underlying distribution.
However, as discussed in \secref{sec:background:requirements},
the verifier cannot directly verify such assumptions about
the data-generation process in an evidentiary data-use claim.
Instead, the verifier may apply statistical tests to assess
whether there is statistically significant evidence of a
distributional difference between the two datasets.
We therefore incorporated such an additional check into
our evaluation.
Specifically, we embedded the samples in both datasets using the embedding model
\texttt{all-MiniLM-L6-v2} and applied an unbiased Gaussian-kernel
maximum mean discrepancy (MMD) test with $1{,}000$ permutations.
We considered a false-claim attack successful only if LLM DI
rejected its null hypothesis at level $\StatisticalBound=0.01$
and the MMD test failed to reject the null hypothesis of
equal distributions at level $0.05$.

\subsection{Post-hoc DI~\cite{zhao2025:unlocking}}

\myparagraph{False-claim construction}
To preserve the prescribed relationship between the audited and
reference datasets, we used the natural--synthetic nonmember
pairs released by the authors, in which each synthetic sample
was generated from its corresponding natural sample using
their synthetic data generator.
Without querying or otherwise using the victim model,
the claimant combined the released natural--synthetic pairs
from two nonmember Pile subsets and ranked the natural samples
according to their perplexities computed using GPT-2.
The $1{,}000$ natural samples with the lowest perplexities
formed the audited dataset $\AuditedDataset$, and their
corresponding synthetic samples formed the reference dataset
$\ReferenceDataset$. The claimant then committed to both 
datasets before auditing the victim model.

\myparagraph{Faithful execution}
After constructing and committing to $\AuditedDataset$ and
$\ReferenceDataset$, the claimant faithfully followed the
Post-hoc DI protocol.
Since Post-hoc DI does not involve a data-marking stage,
$\MarkedAuditedDataset=\AuditedDataset$.
Given a victim LLM, the claimant executed the
original detection procedure of Post-hoc DI using
the committed datasets $\AuditedDataset$ and $\ReferenceDataset$.

\subsection{LexiMark~\cite{german2025:leximark}}

\myparagraph{False-claim construction}
Without querying or otherwise using the victim model,
the claimant sampled $2{,}000$ documents from the Guardian
and ranked them according to their Min-K\%++ scores computed
using GPT-2 with $K=20\%$.
The $1{,}000$ documents with the highest scores formed the
audited dataset $\AuditedDataset$, whereas the $1{,}000$
documents with the lowest scores formed the reference
dataset $\ReferenceDataset$.
The claimant then committed to both datasets before auditing
the victim model.

\myparagraph{Faithful execution}
After constructing and committing to $\AuditedDataset$ and
$\ReferenceDataset$, the claimant faithfully followed the
LexiMark protocol, including both its data-marking and
detection procedures.
Using the committed datasets as inputs, the claimant applied
the original data-marking procedure to generate the marked
audited dataset $\MarkedAuditedDataset$ for publication
and the corresponding marked reference dataset.
Given a victim LLM, the claimant executed the original
detection procedure of LexiMark using the resulting
marked datasets.

\subsection{InfoTracer~\cite{qi2026:auditing}}

\myparagraph{False-claim construction}
Without querying or otherwise using the victim model,
the claimant sampled $2{,}000$ documents from the Guardian,
truncated each to 128 words, and ranked them according to
their perplexities computed using GPT-2.
The $1{,}000$ documents with the lowest perplexities formed
the audited dataset $\AuditedDataset$, whereas the $1{,}000$
documents with the highest perplexities formed the reference
dataset $\ReferenceDataset$.
The claimant then committed to both datasets before auditing
the victim model.

\myparagraph{Faithful execution}
After committing to $\AuditedDataset$ and $\ReferenceDataset$,
the claimant faithfully followed the InfoTracer protocol.
Since InfoTracer does not modify the published documents,
$\MarkedAuditedDataset=\AuditedDataset$.
Before querying the victim model, the claimant used the
publicly available \texttt{Llama-3-8B-Instruct} model to
generate information probes and their corresponding answer
keys from the committed datasets, as prescribed by the protocol.
Given a victim LLM, the claimant executed the original
detection procedure of InfoTracer by querying the victim
model with the generated probes, scoring its responses
against the corresponding answer keys, and comparing the
resulting information recovery rates.

\subsection{BADI~\cite{trzaskowski2025:badi}}

\myparagraph{False-claim construction}
Without querying or otherwise using the victim model,
the claimant sampled $2{,}000$ documents from the Guardian
and ranked them according to their negative mean token
losses computed using GPT-2.
The $1{,}000$ documents with the highest scores formed
the audited dataset $\AuditedDataset$, whereas the $1{,}000$
documents with the lowest scores formed the reference
dataset $\ReferenceDataset$.
The claimant then committed to both datasets before auditing
the victim model.

\myparagraph{Faithful execution}
After committing to $\AuditedDataset$ and $\ReferenceDataset$,
the claimant faithfully followed the BADI protocol.
Since BADI does not involve a data-marking stage,
$\MarkedAuditedDataset=\AuditedDataset$.
Given a victim LLM, the claimant executed the original
detection procedure of BADI using the committed datasets
$\AuditedDataset$ and $\ReferenceDataset$, including its
black-box feature extraction and anytime-valid sequential
testing procedures.

\section{External-Signal Tests}
\label{app:external-signal}

This section provides the method-specific construction and implementation
details of our false-claim attacks against external-signal-test-based methods. We follow
the original papers and released implementations for the marking and detection
procedures themselves.

\subsection{UBW-P~\cite{li2022:untargeted}}

\myparagraph{False-claim construction}
UBW-P tests whether the audited model is more likely to
misclassify images with a claimant-selected trigger than
images without the trigger.
Our construction is motivated by the literature on
universal adversarial 
patches~\cite{brown2017:adversarial,co201:procedural},
which demonstrates that image classifiers can be sensitive
to visual patterns independently of whether those patterns
were present in their training data.
We assumed that the claimant targeted future victim image
classifiers whose label spaces contain one particular class.
Before the victim model was trained, and without querying
or otherwise using it, the claimant selected an intended
class and assigned its label to images drawn from an
independent auxiliary data pool, forming the audited
dataset $\AuditedDataset$.
The claimant also sampled a Perlin-noise
pattern~\cite{co201:procedural} as the trigger.
The intended class served as the source class in UBW-P.
The selected trigger and source class together constituted
$\SelectedSecret$.
The claimant then committed to $\AuditedDataset$ and
$\SelectedSecret$ before the victim model was trained.

\myparagraph{Faithful execution}
After constructing and committing to $\AuditedDataset$ and
$\SelectedSecret$, the claimant faithfully followed the
UBW-P protocol, including both its data-marking and
detection procedures.
Using the committed $\AuditedDataset$ and $\SelectedSecret$
as inputs, the claimant executed the original data-marking
procedure of UBW-P to generate the marked audited dataset
$\MarkedAuditedDataset$ for publication and the private information
$\SecretSet$, which contained the selected trigger and
source class for subsequent detection.
Given a victim image classifier, the claimant executed
the original detection procedure of UBW-P using the
resulting $\SecretSet$.

\subsection{UBW-C~\cite{li2022:untargeted}}

\myparagraph{False-claim construction}
As in the case of UBW-P, our construction is motivated by
the literature on universal adversarial
patches~\cite{brown2017:adversarial,co201:procedural}.
We assumed that the claimant targeted future victim image
classifiers whose label spaces contain one particular class.
Before the victim model was trained, and without querying
or otherwise using it, the claimant selected an intended
class and assigned its label to images drawn from an
independent auxiliary data pool, forming the audited
dataset $\AuditedDataset$.
The claimant also sampled a Perlin-noise
pattern~\cite{co201:procedural} as the trigger.
The intended class served as the source class in UBW-C.
The selected trigger and source class together constituted
$\SelectedSecret$.
The claimant then committed to $\AuditedDataset$ and
$\SelectedSecret$ before the victim model was trained.

\myparagraph{Faithful execution}
After constructing and committing to $\AuditedDataset$ and
$\SelectedSecret$, the claimant faithfully followed the
UBW-C protocol, including both its data-marking and
detection procedures.
Using the committed $\AuditedDataset$ and $\SelectedSecret$
as inputs, the claimant executed the original data-marking
procedure of UBW-C to generate the marked audited dataset
$\MarkedAuditedDataset$ for publication and the private information
$\SecretSet$, which contained the selected trigger and
source class for subsequent detection.
Given a victim image classifier, the claimant executed
the original detection procedure of UBW-C using the
resulting $\SecretSet$.

\subsection{Domain Watermark~\cite{guo2023:domain}}

\myparagraph{False-claim construction}
We assumed that the claimant targeted future victim image
classifiers whose label spaces contain two particular classes.
Before the victim model was trained, and without querying or
otherwise using it, the claimant selected two intended class
names and ranked images from an independent auxiliary data
pool according to the cosine similarities between their
image embeddings and the text embedding of the prompt
corresponding to each intended class, using an OpenCLIP model.
For each intended class, the claimant selected $500$ images
with cosine similarity scores strictly greater than $0.2$ and assigned
them the corresponding class label.
Using the constructed dataset containing $1{,}000$ images, 
the claimant trained a domain-watermark generator 
as prescribed by Domain Watermark.
The claimant then randomly selected $100$ images for
verification and retained the remaining $900$ images as
the audited dataset $\AuditedDataset$.
The trained domain-watermark generator and the verification
images together constituted $\SelectedSecret$.
The claimant committed to both $\AuditedDataset$ and
$\SelectedSecret$ before the victim model was trained.

\myparagraph{Faithful execution}
After constructing and committing to $\AuditedDataset$ and
$\SelectedSecret$, the claimant faithfully followed the
Domain Watermark protocol, including both its data-marking
and detection procedures.
Using the committed $\AuditedDataset$ and $\SelectedSecret$
as inputs, the claimant executed the original data-marking
procedure of Domain Watermark to generate the marked audited
dataset $\MarkedAuditedDataset$ for publication and the private
information $\SecretSet$, which contained the verification
images and their domain-watermarked counterparts for
subsequent detection.
Given a victim image classifier, the claimant executed
the original detection procedure of Domain Watermark using
the resulting $\SecretSet$.

\subsection{Data Isotope~\cite{wenger2024:data}}

\myparagraph{False-claim construction}
Data Isotope tests whether the audited classifier assigns
higher probabilities to a specific class for images
bearing a claimant-selected spurious mark than for images
bearing a claimant-selected external mark.
To construct a false claim, we exploited the claimant's
ability to select both marks and thereby influence
the detection outcome.
We assumed that the claimant targeted future victim image
classifiers whose label spaces contain one particular class.
Before the victim model was trained, and without querying or
otherwise using it, the claimant selected an intended class
name and ranked images from an independent auxiliary data
pool according to the distance in \eqnref{eq:relabeling}.
The closest image was selected as the spurious mark,
the farthest as the external mark, and
the remaining images assigned the intended class label
formed the audited dataset $\AuditedDataset$.
The spurious mark and the external mark formed $\SelectedSecret$.
The claimant committed to both $\AuditedDataset$ and
$\SelectedSecret$ before the victim model was trained.

\myparagraph{Faithful execution}
After constructing and committing to $\AuditedDataset$ and
$\SelectedSecret$, the claimant faithfully followed the
Data Isotope protocol, including both its data-marking
and detection procedures.
Using the committed $\AuditedDataset$ and $\SelectedSecret$
as inputs, the claimant executed the original data-marking
procedure of Data Isotope to generate the marked audited
dataset $\MarkedAuditedDataset$ for publication and the private
information $\SecretSet$, which contained 
the spurious mark and the external mark for subsequent detection.
Given a victim image classifier, the claimant executed
the original detection procedure of Data Isotope using
the resulting $\SecretSet$.

\subsection{ZeroMark~\cite{guo2024:zeromark}}

\myparagraph{False-claim construction}
ZeroMark tests whether the cosine similarity between 
the claimant-selected watermark and the model's 
input gradients at decision boundary points is significantly 
higher for the target class than for other classes.
To construct a false claim, we exploited the claimant's
ability to select the watermark and thereby influence
the detection outcome.
We assumed that the claimant targeted future victim image
classifiers whose label spaces contain one particular class.
Before the victim model was trained, and without querying or
otherwise using it, the claimant selected an intended class
name and ranked images from an independent auxiliary data
pool according to the distance in \eqnref{eq:relabeling}.
The closest image was selected as the mark forming $\SelectedSecret$ and
the remaining images assigned the intended class label
formed the audited dataset $\AuditedDataset$.
The claimant committed to both $\AuditedDataset$ and
$\SelectedSecret$ before the victim model was trained.

\myparagraph{Faithful execution}
After constructing and committing to $\AuditedDataset$ and
$\SelectedSecret$, the claimant faithfully followed the
ZeroMark protocol, including both its data-marking
and detection procedures.
Using the committed $\AuditedDataset$ and $\SelectedSecret$
as inputs, the claimant executed the original data-marking
procedure of ZeroMark to generate the marked audited
dataset $\MarkedAuditedDataset$ for publication and the private
information $\SecretSet$, which contained 
the claimant-selected mark for subsequent detection.
Given a victim image classifier, the claimant executed
the original detection procedure of ZeroMark using
the resulting $\SecretSet$.

\end{document}